\pdfoutput=1
\documentclass[acmlarge, nonacm]{acmart}

\usepackage[export]{adjustbox}
\usepackage{enumitem}
\usepackage{multirow}
\usepackage{arydshln}
\usepackage[table,dvipsnames]{xcolor}
\usepackage{booktabs}
\usepackage{nicematrix,array}
\usepackage{graphicx}
\usepackage[capitalise]{cleveref}

\usepackage[most]{tcolorbox}
\tcbuselibrary{listings, breakable}

\usepackage{xspace}
\newcommand{\ToolName}{HomeAsk\xspace}

\newcommand{\authoremail}[1]{\unskip, \nolinkurl{#1}}

\begin{document}

\title[Question Answering over Ambient Sensor Data with HomeAsk]{Talking to Your Home's Data: Label-Free Question Answering\texorpdfstring{\\}{ }over Ambient Sensor Data with HomeAsk}

\author{Alexander Karpekov}
\orcid{0009-0006-5317-2991}
\affiliation{%
  \institution{Georgia Institute of Technology}
  \city{Atlanta}
  \state{Georgia}
  \country{USA}
  \authoremail{alex.karpekov@gatech.edu}
}

\author{Sourish Gunesh Dhekane}
\orcid{0009-0004-0035-819X}
\affiliation{%
  \institution{Georgia Institute of Technology}
  \city{Atlanta}
  \state{Georgia}
  \country{USA}
  \authoremail{sourish.dhekane@gatech.edu}
}

\author{Mengyu Yang}
\orcid{0009-0005-9740-6561}
\affiliation{%
  \institution{Georgia Institute of Technology}
  \city{Atlanta}
  \state{Georgia}
  \country{USA}
  \authoremail{my.yang@gatech.edu}
}

\author{Sonia Chernova}
\orcid{0000-0001-6320-0825}
\affiliation{%
  \institution{Georgia Institute of Technology}
  \city{Atlanta}
  \state{Georgia}
  \country{USA}
  \authoremail{chernova@gatech.edu}
}

\author{Thomas Pl{\"o}tz}
\orcid{0000-0002-1243-7563}
\affiliation{%
  \institution{Georgia Institute of Technology}
  \city{Atlanta}
  \state{Georgia}
  \country{USA}
  \authoremail{thomas.ploetz@gatech.edu}
}

\renewcommand{\shortauthors}{Karpekov et al.}

\authorsaddresses{}

\begin{abstract}
\noindent\textbf{Abstract.}\enspace\noindent
Residents of instrumented homes and their caregivers often need insight into behavior that goes beyond discrete activity labels, such as whether meals are regular, whether nights are disrupted, or whether a routine has changed over months. 
Ambient sensors capture these behaviors continuously and unobtrusively, but traditional human activity recognition maps sensor data to closed label sets, and existing question-answering approaches largely target wearables or assume that every question can be answered from the available data. 
We formulate Human Activity Retrieval (HART), the task of retrieving, interpreting, and aggregating over time the sensor data that match a natural-language description of behavior, while explicitly determining whether a home's sensors can observe what is asked. 
We introduce HomeAsk, a system for HART over ambient smart-home sensors. Inspired by vision--language models, HomeAsk aligns unannotated sensor activation sequences with language, so that behaviors can be retrieved with natural-language queries without predefined activity labels. 
To answer a question, an LLM planner decomposes it into behaviors the home's sensors can observe; the matching windows are measured with deterministic statistics, and a second LLM call reports an answer constrained to these measurements or explains why the question cannot be answered. On 29 questions collected from caregiver interviews and run on recordings from three homes, HomeAsk reached a correct outcome for 76\% of question--home pairs, either a supported answer or a justified refusal, as judged step by step by three independent raters. Grounding language in ambient sensor sequences also improved retrieval of annotated activities, raising mean average precision from 0.40 for a text-only baseline to 0.51.
\end{abstract}


\begin{teaserfigure}
  \centering
  \includegraphics[width=\textwidth]{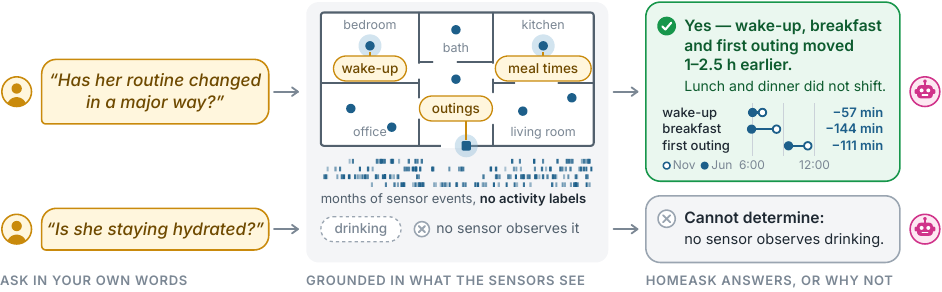}
  \caption{\ToolName{} lets people talk to their home's sensor data. Motion and door sensors unobtrusively record months of everyday life, but traditional Human Activity Recognition (HAR) approaches usually reduce it to a fixed list of activity labels. \ToolName{} instead answers questions posed in plain language: it links each question to what the home instrumentation can observe, finds the matching moments in months of unlabeled events, and replies with measured evidence, or explains why the sensors cannot report on it. Here, a question about a changed routine is traced to wake-up, meal, and outing times, and seven months of data show mornings shifting 1--2.5 hours earlier. A question about hydration is declined because no sensor observes drinking.}
  \Description{A three-column diagram. The left column, labeled ``Ask in your own words'', shows a person asking two questions: ``Has her routine changed in a major way?'' and ``Is she staying hydrated?''. In the middle column, labeled ``Grounded in what the sensors see'', a floor plan of a home shows motion sensors as dots and a door sensor as a square. Words from the first question are pinned to the sensors that observe them: ``wake-up'' to a motion sensor in the bedroom, ``meal times'' to a motion sensor in the kitchen, and ``outings'' to the sensor on the front door. Below the floor plan, a barcode-like strip stands for months of sensor events with no activity labels. For the second question, the word ``drinking'' is marked as having no sensor that observes it. In the right column, labeled ``HomeAsk answers, or why not'', the system answers the first question: ``Yes, wake-up, breakfast and first outing moved 1--2.5 h earlier. Lunch and dinner did not shift'', with a small chart showing that between November and June wake-up moved 57 minutes, breakfast 144 minutes, and first outing 111 minutes earlier. For the second question it answers: ``Cannot determine: no sensor observes drinking.''}
  \label{fig:teaser}
\end{teaserfigure}

\maketitle

\section{Introduction}

Human behavior is expressed through a wide range of daily activities, many of which are closely linked to health and well-being. Prolonged sedentary behavior has been associated with negative health outcomes \cite{ploetz_sedentary_2013, biswas2015sedentary}, while consistent physical activity supports cardiovascular and cognitive function \cite{warburton2006health, hillman2008smart}. Beyond coarse measures of activity, people and their caregivers are often interested in higher-level questions, such as \textit{``Have I developed a habit of late-night snacking?''} \cite{choe2014} or \textit{``Is dad feeling well today?''} \cite{van2017understanding}. 
These questions arise in many settings. A prominent one is aging in place, where they are often asked from a distance: family caregivers who live elsewhere want awareness of a parent's daily activities and of how they change over longer periods, and in-home sensing systems that provide this awareness have been valued in field deployments \cite{rowan2005digital, consolvo2004carenet, dadlani2010aurama}.
Ambient sensors installed in the home can capture these routines unobtrusively and continuously, but turning their output into answers to such questions remains an open problem.

The dominant paradigm for assessing behavior from sensor data is Human Activity Recognition (HAR) \cite{bulling2014tutorial, bouchabou2021survey, dhekane2025transfer}, which treats activity understanding as a supervised classification task: each segment of sensor data is assigned one of a fixed set of activity labels, such as \textit{cooking}, \textit{eating}, or \textit{sleeping}, using rule-based heuristics \cite{riboni2016analysis, chen2011knowledge, riboni2011owl} or learned models \cite{s130505460, liciotti2020sequential, van2008accurate}. Modern HAR systems are accurate on these predefined categories, but they operate under a closed-world assumption. A question such as \textit{``Is the door ever open at night?''} has no corresponding label, and even a question that labels can partly support, such as \textit{``Has her routine changed?''}, requires someone to manually aggregate and interpret the recognized activities. Systems that assess routines or detect behavioral change automatically do exist \cite{virone2008behavioral, hayes2008unobtrusive, dawadi2013automated}, but each answers a question fixed when it was designed.

Recent work has begun to move beyond fixed labels toward language. Question answering systems and benchmarks pair sensor data with natural-language questions \cite{xing2021deepsqa, reichman2025sensorqa, yu2025sensorchat}, models describe sensed activity in text \cite{chen2024sensor2text}, and large language models (LLMs) reason over sensor data rendered as text, including zero-shot recognition of activities in smart homes \cite{ouyang2024llmsense, englhardt2024classification, merrill2026transforming, civitarese2025_adl_llm, dhekane2025thou}. These approaches leave three gaps for the setting above. 
First, most target wearable sensors, whose effectiveness depends on users consistently wearing them; inconvenience and inconsistent adherence are known barriers to long-term use, particularly among older adults \cite{moore2021older, bian2021attitudes}.
Second, several rely on activity annotations to generate questions and answers or to align sensor data with language, which ties what they can answer back to the label set. Third, they assume a question can be answered from the available data, without determining whether a home's sensors can observe what is being asked.

In this work, we formalize \underline{H}uman \underline{A}ctivity \underline{R}e\underline{T}rieval (HART): the problem of retrieving and interpreting segments of sensor data that correspond to a natural-language description of behavior, and aggregating them over time to answer a question, without a predefined label set. 
We present \ToolName{}, a system for HART over ambient smart-home sensors. 
With \ToolName{}, residents and the people who support them can ask questions about everyday routines in their own words, at any level of abstraction and over any time span, and receive an answer grounded in the home's sensor data, or a clear statement of what the sensors cannot tell, without the need to define or label activities in advance.
In a training and indexing phase, \ToolName{} segments a home's sensor stream into short windows, describes each window with an automatically generated caption, and aligns a sensor encoder with a pretrained text encoder, so that any sentence can be compared directly with every window of the home; no activity labels are used. To answer a question, an LLM planner reads the home's sensor inventory, decides which parts of the question these sensors can observe, and decomposes those parts into concrete behaviors with retrieval queries. \ToolName{} retrieves the matching windows for each behavior, measures their amount, timing, and change over time with fixed statistical code, and a second LLM call reports an answer constrained to these measurements, or explains why the question cannot be answered in this home.

We evaluate \ToolName{} on three homes from the CASAS datasets \cite{cook2013casas} in two ways. First, we collected 29 questions from interviews with caregivers and ran each in all three homes; three independent raters judged every step of the pipeline, from the answerability decision to the final findings. \ToolName{} reached a correct outcome for 76\% of the 87 question--home pairs.
Of the 48 questions that both \ToolName{} and the raters considered answerable, 42 (87.5\%) passed every later step and ended in findings the raters judged supported.
Whether a home's sensors can answer a question is often a matter of judgment even for people, and we return to this decision in \cref{sec:discussion_unanswerable}.
Second, to test whether grounding language in sensor data is worth its cost compared with simply describing the data in text, we retrieved annotated activities with natural-language queries, using the annotations only for scoring. Retrieval over \ToolName{}'s sensor embeddings reached a mean average precision of 0.51, against 0.40 for retrieval over text descriptions of the same windows, a significant improvement across activities. These values are macro-averaged over activities, including rare ones. Retrieval and classification metrics are not directly comparable, but these values are of a similar magnitude to the macro $F_1$ of recent zero-shot, text-based recognition on the same homes \cite{dhekane2025thou}, and \ToolName{} additionally supports queries beyond any label set.

Our main contributions are:
\begin{itemize}
    \item \textbf{\ToolName{}}, a system that aligns ambient sensor data with language without activity labels, and answers questions about everyday behavior through instrumentation-aware planning, retrieval, deterministic measurement, and constrained reporting.
    
    \item \textbf{A stage-wise human evaluation on questions collected from caregivers}, in which independent raters judge each step of the pipeline, including its decisions to decline, rather than scoring predicted activity labels against annotations as is common for smart-home datasets.
    
    \item \textbf{Evidence that grounding language in sensor sequences improves retrieval} over text-only representations of the same data, on activity annotations from three homes.
\end{itemize}
\section{Problem Formulation}
\label{sec:problem_formulation}

\begin{figure}
    \centering
        \includegraphics[width=0.9\linewidth]{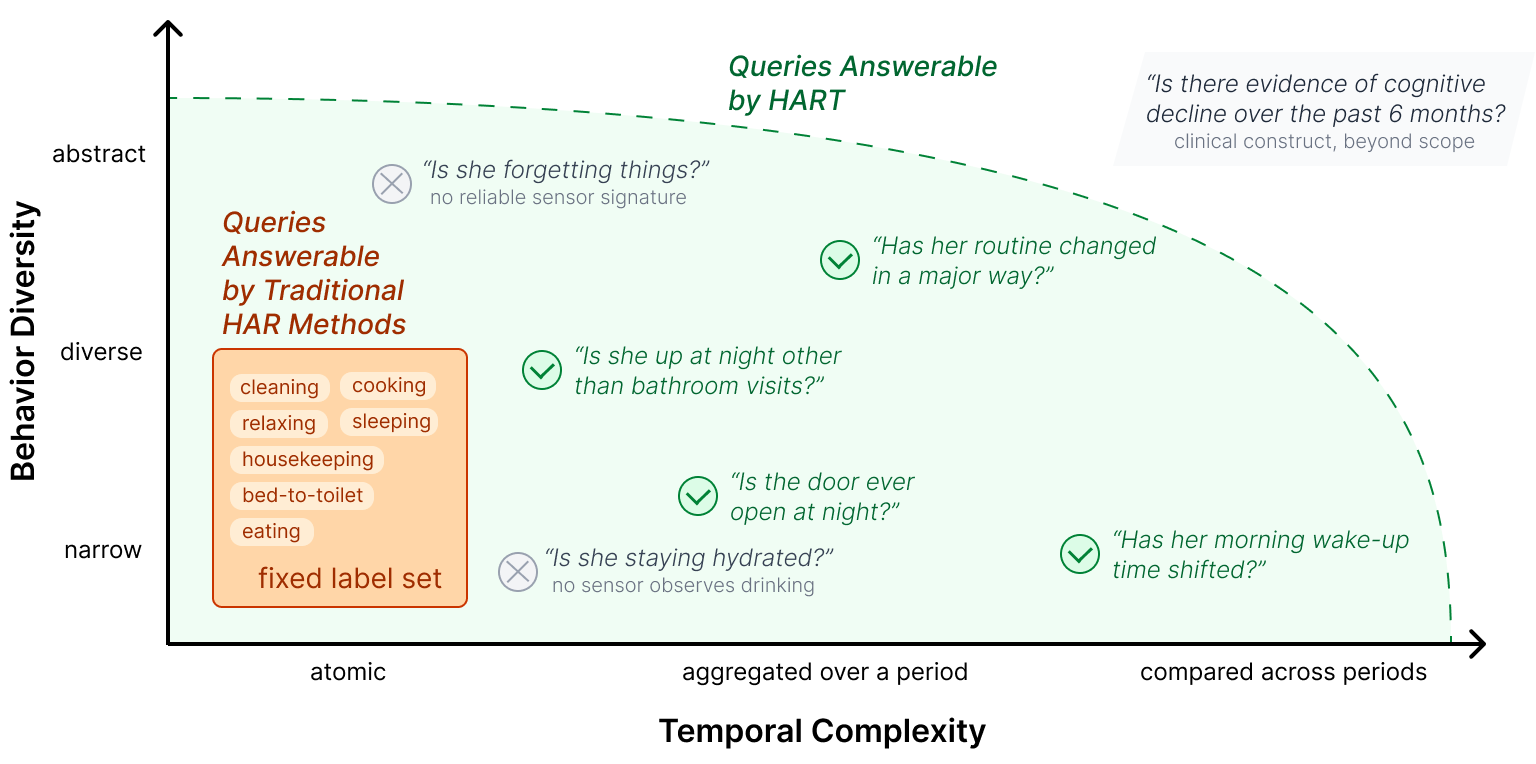}
        \Description{A two-dimensional chart of the query space. The horizontal axis is temporal complexity, from atomic, to aggregated over a period, to compared across periods. The vertical axis is behavior diversity, from narrow, to diverse, to abstract. A small orange box in the bottom-left corner, labeled as queries answerable by traditional HAR methods, contains a fixed label set: cleaning, cooking, relaxing, sleeping, housekeeping, bed-to-toilet, and eating. A much larger green region bounded by a dashed curve, labeled as queries answerable by HART, covers most of the chart and contains caregiver questions marked with check marks: "Is the door ever open at night?", "Is she up at night other than bathroom visits?", "Has her routine changed in a major way?", and "Has her morning wake-up time shifted?". Two questions inside the region are crossed out as unanswerable from the sensors: "Is she staying hydrated?" (no sensor observes drinking) and "Is she forgetting things?" (no reliable sensor signature). Outside the region, in the top-right corner, "Is there evidence of cognitive decline over the past 6 months?" is marked as a clinical construct beyond scope.}
    \caption{The query space of human activity retrieval, illustrated with questions from our caregiver study (some shortened) and one clinical question outside the study. Queries vary in temporal complexity, from atomic queries about a single moment to queries that aggregate or compare behavior over weeks or months, and in behavior diversity, from narrow events to abstract concepts such as a routine. Traditional HAR covers only atomic queries that match a fixed set of activity labels; HART extends to queries that aggregate, compare, and compose behaviors over time ($\checkmark$). Independently of both dimensions, some questions cannot be answered with ambient sensors ($\otimes$), and clinical constructs such as cognitive decline lie beyond what sensor data alone can establish.}
    \label{fig:query_space}
\end{figure}

We define \textbf{\underline{H}uman \underline{A}ctivity \underline{R}e\underline{T}rieval (HART)} as the task of retrieving and interpreting segments of sensor data that correspond to a natural-language description of human behavior, without restricting the description to a predefined set of activity labels.
Traditional HAR learns a mapping from sensor data to labels, $f: X \rightarrow Y$, where $Y$ is a fixed set of activities. HART reverses the direction: given a collection of sensor segments $D$ and a query $q$ from an open-ended space $\mathcal{Q}$ of natural-language descriptions, it returns the segments that match the query, $g(q) \subseteq D$.
Rather than assigning each segment one of a few labels, a HART system must interpret an arbitrary description and ground it in observed sensor patterns. Many questions people ask, however, are not single descriptions but combinations of them, aggregated over time: answering \textit{``Has her morning wake-up time shifted?''} requires retrieving every instance of the resident leaving the bedroom in the morning and then measuring how their timing changes over months. A HART system therefore answers a question by (1) decomposing it into retrievable behaviors, (2) retrieving each, and (3) aggregating the results over the relevant time span.

Whether a question can be answered depends on the sensors installed in a particular home. Let $\mathcal{M}$ denote a home's sensor instrumentation, i.e., which sensors exist, where they are, and what they monitor. Ambient motion and contact sensors observe presence, movement between rooms, and door use, but not posture, objects, or hand actions. The same question may therefore be answerable in one home and not in another: \textit{``Is she struggling to go up and down stairs?''} can be answered only in a home that has stairs in the first place, and \textit{``Is she staying hydrated?''} cannot be answered by motion and door sensors in any home. A HART system must determine, given $\mathcal{M}$, which parts of a question the sensors can observe, answer those, and state explicitly what it cannot answer and why.

\paragraph{The query space.}
To characterize the queries a HART system must support, we describe them along two dimensions (\cref{fig:query_space}). We draw examples from questions that caregivers asked in our study (\cref{sec:results_analyst}), but the characterization applies to other sensing domains as well:

\begin{itemize}
    \item \textbf{Temporal complexity} captures how much of the recording a query must consider. At the lower end are \emph{atomic} queries that describe a behavior within a short window, such as \textit{cooking} or a \textit{bed-to-toilet} transition, the event-level activities common in the HAR literature. Further along are queries that \emph{aggregate} over a defined period, such as \textit{``Is the door ever open at night?''}, and at the upper end are queries that \emph{compare} periods, such as \textit{``Has her routine changed in a major way?''}, which require measuring a behavior repeatedly and testing for change across weeks or months.
    \item \textbf{Behavior diversity} captures how varied the sensor evidence for a query is. Narrow queries have a consistent sensor signature, such as a door opening, which involves one sensor in one place. Diverse queries span many actions and locations: \textit{cleaning} may involve vacuuming the living room, wiping a table, or tidying the bedroom. At the upper end are abstract concepts that have no single signature and must be composed from several behaviors: a \textit{routine} may be decomposed into waking up, meals, and outings, while \textit{``Is she forgetting things?''} has no reliable composition from ambient sensors at all. Clinical constructs such as cognitive decline lie beyond this range, since sensor retrieval alone cannot establish them.
\end{itemize}

In practice, the two dimensions are correlated: questions about longer periods tend also to involve more diverse behaviors, since high-level questions about a person's life, such as whether a routine has changed, combine many behaviors observed over weeks or months. Answerability is independent of both: a simple query can be unanswerable in one home, and a complex one answerable in another.

\paragraph{Requirements.}
Traditional HAR systems cover only the atomic column of \cref{fig:query_space}, where a query corresponds directly to a predefined label. Prior systems that assess routines or detect behavioral change over time do exist \cite{virone2008behavioral, hayes2008unobtrusive, dawadi2013automated}, but each answers a question fixed when the system was designed. Supporting the full query space requires four capabilities:
\begin{enumerate}
    \item \textbf{Open-world semantics:} Retrieving behaviors described in arbitrary language, including concepts absent from any label set.
    \item \textbf{Multi-granular abstraction:} Composing or regrouping behaviors at different levels of abstraction, such as decomposing a routine into daily anchors.
    \item \textbf{Longitudinal aggregation:} Measuring retrieved behaviors over days, weeks, or months and testing how they change, for questions posed at query time rather than at design time.
    \item \textbf{Instrumentation awareness:} Deciding, for a given home, which parts of a question its sensors can observe, and declining the rest with an explanation.
\end{enumerate}

\ToolName{} addresses all four: retrieval in a shared sensor--language embedding space provides the first, LLM planning provides the second and fourth, and deterministic measurement over retrieved windows provides the third.
\section{Related Work}

Most research on smart-home activity monitoring and behavioral analysis has treated HAR as the end goal. 
Yet the caregivers and practitioners who rely on these systems rarely ask which activity occurred in a given window; they want to know what a person’s daily behavior looks like and how it changes over time. 
Our review follows this shift.
We summarize recent trends in smart-home HAR, and then methods that retrieve data from natural-language queries, which form the technical basis of our retrieval step. 
Finally, we discuss works that focus beyond recognition, from automated assessment of routines to systems that answer questions about long-term sensor data, and we position \ToolName{} against them.

\subsection{Trends in Smart-Home HAR}
The overarching goal of HAR in smart homes is to support applications such as health monitoring, routine discovery, and assistive living, which are especially important for older adults and other at-risk populations \cite{rashidi2012survey, morita2023health, fritz2022nurse, civitarese2017behavioral}. 
Over the last decade, the methods proposed to perform HAR have evolved from heuristic and rule-based approaches \cite{chen2011knowledge, riboni2011owl} to more data-driven machine learning models \cite{krishnan2014activity, s130505460}, subsequently advancing to deep learning architectures \cite{thukral2025layout, alaghbari2022activities, liciotti2020sequential}, and more recently toward exploring multimodal representation learning and foundation model–based approaches that target generalization and zero/few-shot inference \cite{dhekane2025thou, civitarese2025_adl_llm, takeda2024synergistic, transformers_for_smarthome2025}.
We group recent work along four directions.

\subsubsection{Neural Network Architectures}
A central challenge in smart-home HAR is to learn meaningful representations of sequential sensor data. 
Recurrent architectures, such as recurrent neural networks (RNN), long short-term memory (LSTM), and gated recurrent units (GRU), have been widely used for this purpose \cite{liciotti2020sequential, alaghbari2022activities, bouchabou2021using}. 
More recently, Transformers have been used to improve these sequence representations \cite{transformers_for_smarthome2025, liu2025marauders, zhao2025care}. 
In addition to capturing time-series dependencies, encoding spatial and relational structure is also explored in the literature using graph neural networks \cite{plotz2024using, fiori2024gnn, ye2023graph}. 

\subsubsection{Training Paradigms}
Because HAR is a classification task, many methods in the literature use a supervised learning objective, either entirely or in the fine-tuning phase \cite{hiremath2022bootstrapping}, where cross-entropy loss is used to optimize the predictions of the model. 
However, to guide representation learning using the readily available unlabeled data, self-supervised pretraining methods have also been explored in the literature \cite{fiori2026domusfm}.
Another way to reuse the representations is to perform transfer learning, where the encoder is trained on one domain and transferred to another domain, to recognize similar kinds of activities \cite{dhekane2025transfer, thukral2025layout, van2010transferring}.

\subsubsection{Multimodality}
Leveraging data from multiple sensing modalities requires the model to build a joint representation space, where semantically similar data from each modality is projected closer to each other, irrespective of the modality it originated from. 
To address this challenge, several works explore language-based representations, either learning word embeddings over sensor events \cite{bouchabou2021using} or converting sensor data into text that pretrained sentence encoders embed \cite{dhekane2025thou, thukral2025layout}, to obtain embeddings that transfer across homes and layouts.
Such an approach also enables zero-shot recognition capabilities, as the language embeddings encode semantics of the activity labels as well \cite{dhekane2025thou, takeda2024synergistic}. 
Beyond the natural-language modality, smart-home layouts in the form of floor plans that show sensor instrumentation (which sensors are placed where) can also be leveraged as the visual modality input to the HAR system.
Specifically, You et al.~\cite{transformers_for_smarthome2025} use embeddings of this floor plan, along with the natural-language embeddings, to enhance HAR performance.

\subsubsection{Large Language Models}

Another way to perform zero/few-shot HAR is to draw on the world knowledge that large language models hold about activities, sensors, and home layouts.
A prominent line of work therefore prompts LLMs with textual descriptions of the sensor data and the home layout \cite{civitarese2025_adl_llm, cleland2024leveraging, xia2023unsupervised}.
This fits ambient sensors well: their events are discrete and already meaningful, so a window reduces to a few short statements, such as a kitchen motion sensor turning on.
High-frequency signals such as IMU data are harder to express this way, since a few seconds of data become hundreds of numerical values that LLM tokenizers split into fragments without preserving their numerical or temporal relationships \cite{spathis2024first, gruver2023large, li2025sensorllm}.
In practice, such signals are downsampled before prompting \cite{ji2024hargpt} or encoded by a separate sensor model whose embeddings are passed to the LLM \cite{li2025sensorllm}.

Despite these advances, HAR methods remain limited by how the task is formulated: they learn a mapping from sensor windows to activity labels.
Searching for behavior and obtaining behavioral insights requires the reverse, a mapping from natural-language queries to the relevant sensor data, and from there to a textual answer. 
We therefore review retrieval methods next.

\subsection{Retrieval with Natural-Language Queries}
Cross-modal retrieval with natural-language queries advanced substantially with CLIP, which aligned images and text in a shared embedding space through contrastive training \cite{clip_2021}.
This enabled zero-shot retrieval without task-specific supervision and became the basis of modern language-based retrieval systems.
Similar ideas were explored for the audio \cite{wu2022wav2clip}, IMU \cite{imu2clip2022}, and other modalities such as depth and thermal signals \cite{girdhar2023imagebind}, aligning them with natural-language representations for effective retrieval.

We follow a similar approach: embeddings of sensor windows, which reflect both where and when events occur, are aligned with textual descriptions of the same windows through a contrastive loss.

From a technical standpoint, the retrieval task can be categorized into two types: (\textit{i}) sparse retrieval and (\textit{ii}) dense retrieval \cite{info_retrieval_2008, robertson2009probabilistic, karpukhin2020dense}. 
Sparse retrieval methods focus on projecting natural-language queries into a high-dimensional space, where exact matches of the terms are retrieved from a large database. 
However, these methods do not consider the underlying semantics of the queries, making them ineffective for more open-ended queries. 
Dense retrieval, on the other hand, leverages semantic embeddings to retrieve nearest-neighbor instances that are close to the query's underlying meaning. 
\ToolName{} uses dense retrieval: windows are retrieved by embedding similarity and then passed to deterministic measurement, whose statistics a language model reports.

\subsubsection{Evaluation Metrics for Retrieval}
Retrieval is evaluated with largely the same metrics across modalities, including (\textit{i}) precision at $k$ (P@$k$), the fraction of relevant items among the top $k$ results; (\textit{ii}) mean average precision (mAP), which averages precision over the ranks of all relevant items and thus reflects ranking quality across the full result list; and (\textit{iii}) mean reciprocal rank (MRR), the mean inverse rank of the first relevant result \cite{info_retrieval_2008}. We report all three in our results.

\subsection{Beyond HAR: Assessing and Querying Everyday Behavior}
Using smart-home data to assess routines is not an entirely new task. 
Prior research has focused on modeling circadian rhythms and warning caregivers of deviations \cite{virone2008behavioral}, measuring cognitive impairment \cite{hayes2008unobtrusive, kaye2011intelligent}, predicting clinical scores \cite{dawadi2013automated, alberdi2018smart}, and detecting abnormal behavior \cite{riboni2016analysis, sprint2017unsupervised}. 
However, each of these tasks answers a specific question that is fixed at design time, along with features chosen in advance during the design phase of the underlying models.
TAO \cite{boovaraghavan2023tao} infers higher-level contexts from daily activity patterns, including on CASAS smart-home data, by combining ontologies with temporal clustering; like the systems above, it targets contexts defined in advance rather than arbitrary questions.

More recently, a line of work has adopted a methodology close to ours, in which a model interprets a question, the relevant sensor data are retrieved or extracted, and the result is summarized into an answer.
These works include: (\textit{i}) DeepSQA that answers templated questions over the body-worn, object, and ambient sensors of the Opportunity dataset \cite{xing2021deepsqa}; (\textit{ii}) Sensor2Text that supports conversations about activities captured by wearables \cite{chen2024sensor2text}; (\textit{iii}) LLM-based systems that reason over sensor data rendered as text \cite{ouyang2024llmsense, englhardt2024classification, merrill2026transforming}; and (\textit{iv}) SensorQA, a benchmark of 5.6K questions over smartphone and smartwatch data \cite{reichman2025sensorqa}, together with SensorChat, a question answering system built and evaluated on it \cite{yu2025sensorchat}.
Together, these works shift the focus from HAR with a fixed label set toward more open-ended questions about everyday life. 
However, they differ from \ToolName{} in three specific ways.
First, except for DeepSQA and LLMSense, which also use object or environmental sensors, these works primarily use wearable sensors.
This matters for the populations most likely to benefit from such systems: long-term wearable use among older adults depends on motivation, ease of use, and how well the device fits into daily life \cite{moore2021older}, and older adults have expressed more mixed attitudes toward wearables than toward ambient sensors installed in the home \cite{bian2021attitudes}.
Second, DeepSQA, SensorQA, and SensorChat depend on ground-truth activity annotations provided by the dataset for question generation, answer generation, and sensor-language alignment, respectively. 
This ties the questions they can answer to the dataset's activity labels. 
Moreover, DeepSQA and SensorChat require question--answer pairs for training, whereas \ToolName{} is trained on textual descriptions generated without any such paired dataset. 
Finally, to the best of our knowledge, none of these works explicitly addresses whether a question can be answered with the available sensors, either in the method or in the evaluation.

\ToolName{} addresses these gaps for smart homes with ambient sensors. It is trained without activity annotations, using textual descriptions generated from each window's sensor events, locations, and timing, so that it can answer questions beyond any label set; and its planner reasons over each home's sensor instrumentation, declining questions the sensors cannot answer and stating why.
\section{The \ToolName System}
\label{sec:architecture}

\begin{figure}
    \centering
        \includegraphics[width=1.0\linewidth]{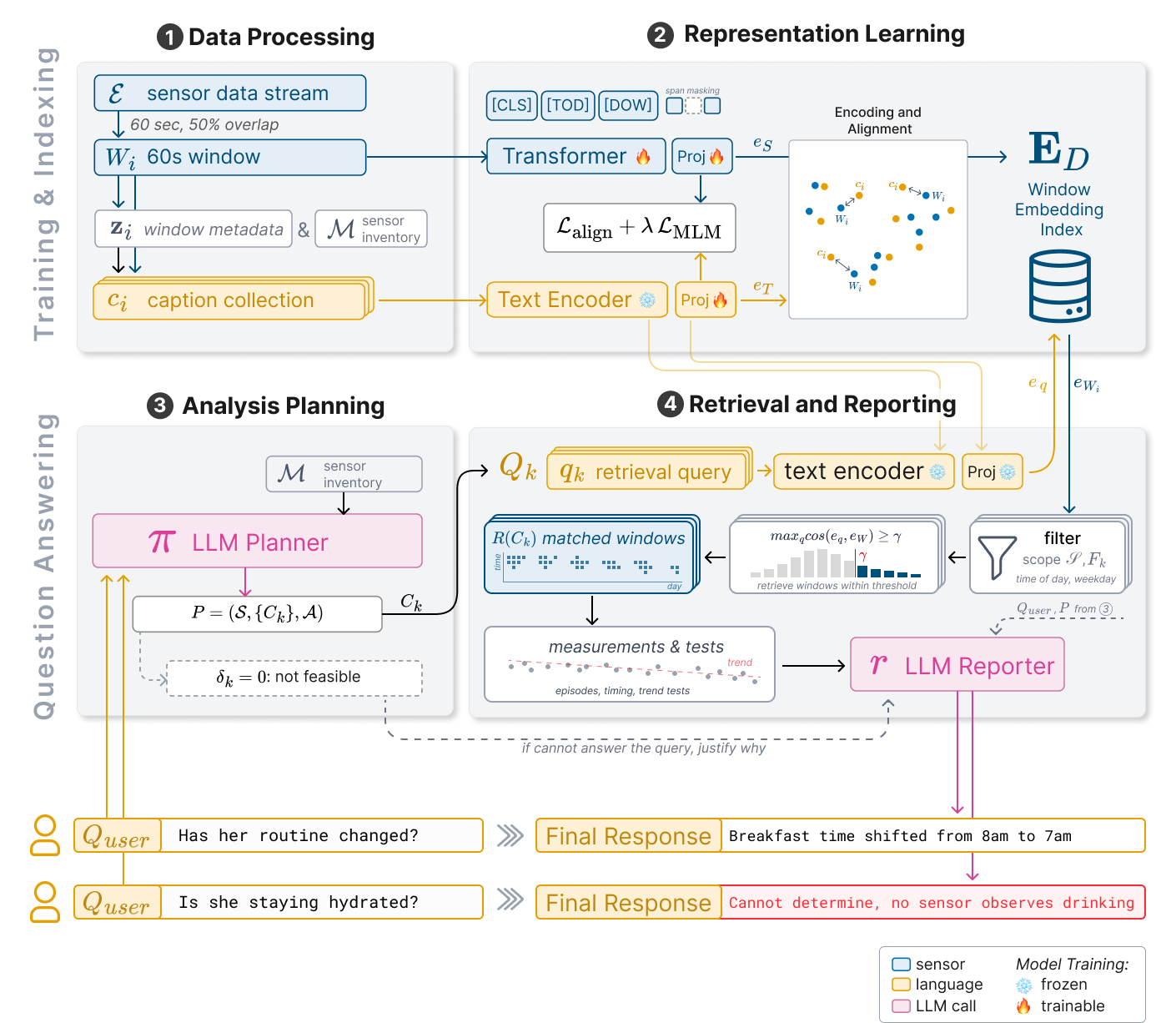}
        \Description{A diagram of the HomeAsk pipeline in two rows. The top row, training and indexing, has two panels. In panel 1, data processing, the sensor data stream is cut into 60-second windows with 50\% overlap, and each window is combined with window metadata and the home's sensor inventory to produce a collection of captions. In panel 2, representation learning, a trainable Transformer with special CLS, time-of-day, and day-of-week tokens and span masking encodes each window, and a frozen text encoder with a trainable projection encodes its captions; both are trained with an alignment loss plus a masked-language-modeling loss, so that windows and captions meet in a shared embedding space, and all window embeddings are stored in a window embedding index. The bottom row, question answering, also has two panels. In panel 3, analysis planning, an LLM planner reads the user's question and the sensor inventory and outputs a plan of a scope, a set of behavior concepts, and analyses, or marks the question as not feasible. In panel 4, retrieval and reporting, each concept's retrieval queries are embedded by the text encoder, the window index is filtered by scope, time of day, and weekday, windows whose cosine similarity exceeds a threshold are retrieved, measurements and trend tests are computed over the matched windows, and an LLM reporter writes the answer or justifies why the question cannot be answered. Two examples at the bottom show the final responses: "Has her routine changed?" is answered with "Breakfast time shifted from 8am to 7am", and "Is she staying hydrated?" is answered with "Cannot determine, no sensor observes drinking".}
        \caption{The \ToolName{} pipeline. \textbf{Training and indexing} learns a shared embedding space for sensor windows and text and encodes a home's full record once; \textbf{question answering} turns a user's question into retrieval over that record and an answer grounded in the retrieved data, or into an explicit refusal when the home's sensors cannot observe what is asked. (1) The sensor stream is segmented into 60-second windows $W_i$, each paired with automatically generated captions $c_i$. (2) A sensor encoder is aligned with a frozen text encoder, and all windows are encoded into the index $\mathbf{E}_D$. (3) Given the home's sensor inventory $\mathcal{M}$, an LLM planner $\pi$ decides which parts of the question $Q_{\text{user}}$ this home's sensors can observe and decomposes it into concepts $C_k$ with retrieval queries and filters. (4) Windows matching each concept above the similarity threshold $\gamma$ form $R(C_k)$; deterministic measurements and tests summarize them over time, and an LLM reporter $r$ writes the response. The bottom shows both outcomes: a grounded answer and a refusal.}
    \label{fig:model_architecture}
\end{figure}

\ToolName{} answers natural-language questions about a person's behavior using data from the ambient sensors in their home, without training on any activity labels. It realizes the HART formulation of \cref{sec:problem_formulation}, in which a question is answered by retrieving the behaviors it refers to and aggregating them over time, in two phases (\cref{fig:model_architecture}). In the \textit{training and indexing} phase, \ToolName{} (1)~segments the sensor stream into short windows and describes each one with an automatically generated caption, and (2)~learns a shared embedding space in which sensor windows and text can be compared directly; every window is then encoded into a searchable index $\mathbf{E}_D$. In the \textit{question answering} phase, which runs for every question $Q_{\text{user}}$, (3)~a language model produces a plan $P$ that breaks the question into observable concepts $C_k$, given this home's sensor instrumentation, and (4)~\ToolName{} retrieves the matching windows $R(C_k)$ for each concept, measures how those behaviors occur and change over time, and reports the answer.

We illustrate each stage with a question someone might ask about a person who lives alone in an instrumented home: \textit{``Has her routine changed in a major way?''} Answering the question requires deciding which observable events make up a routine in this particular home (for instance, leaving the bedroom in the morning, or time spent in the kitchen around midday), finding every occurrence of them in months of unlabeled sensor data, and testing whether their timing has changed.

\subsection{Data Processing}
\label{sec:data_processing}

Ambient sensors in a home produce discrete, sequential events (a motion sensor turning on, a door opening) rather than the continuous signals of wearable inertial sensors. Prior work has modeled such data successfully as sequences of sensor events, using sequential models \cite{liciotti2020sequential, alaghbari2022activities, bouchabou2021using}, or as natural-language descriptions of sensor activity, using language models \cite{dhekane2025thou, transformers_for_smarthome2025, thukral2025layout}. \ToolName{} combines both views: it segments the sensor stream into short windows of events and pairs each window with an automatically generated caption in natural language, without any activity labels.

\paragraph{Sensor events and windows.}
A home's sensor record is a stream of events $\mathcal{E} = \{(s_m, v_m, t_m)\}_{m=1}^{|\mathcal{E}|}$, where $s_m$ is a sensor identifier (e.g., a motion sensor in the kitchen), $v_m$ is the value it reports (\textsc{on}/\textsc{off} for motion, \textsc{open}/\textsc{close} for contacts), and $t_m$ is a timestamp. 
Following \citet{civitarese2025_adl_llm}, we segment $\mathcal{E}$ into windows of 60 seconds that overlap by 30 seconds, keeping windows with at least three events. The result is the home's dataset of windows $D = \{W_1, \dots, W_N\}$, where each window
\begin{equation}
W_i = \{(s_j, v_j, t_j)\}_{j=1}^{L_i}, \qquad t_j \in [\,t^0_i,\; t^0_i + 60\,\text{s}\,),
\label{eq:window}
\end{equation}
is the variable-length sequence of $L_i$ events that occur within 60 seconds of the window's start time $t^0_i$.

\paragraph{Captions.}
For each window, following \citet{dhekane2025thou}, a rule-based generator writes a short description of what the sensors show. It first extracts the window's metadata $\mathbf{z}_i = \phi(W_i)$: the time of day, the day of the week, the rooms in which sensors got activated, and any fixture-specific sensors involved (e.g., a refrigerator or front-door contact). It then fills sentence templates with $\mathbf{z}_i$, producing a set of four captions $\mathcal{C}_i$ with the same content but different wording, for example \textit{``The resident is in the kitchen near the dining table on Tuesday in the early morning''} and \textit{``On Tuesday morning, dining table sensor was triggered in the kitchen area''}. During training, one caption $c_i \in \mathcal{C}_i$ is sampled uniformly in each epoch so that the model does not latch onto a single phrasing. Captions describe only where and when activity occurred, not what the resident was doing, since no activity annotations are used; they require no annotation and can be generated for every window of any home whose sensor locations are known.

\subsection{Representation Learning}
\label{sec:representation_learning}

\ToolName{} learns two representations: a sequence representation of each sensor window, produced by a sensor encoder trained from scratch (\cref{sec:sensor_encoder}), and a text representation of captions and queries, produced by a pretrained text encoder (\cref{sec:text_encoder_details}). Prior work has shown that sequence encoders learn informative embeddings of smart-home event sequences \cite{karpekov2025discover, transformers_for_smarthome2025}. These embeddings, however, are not directly interpretable: to relate them to behavior, they must be passed through an additional step, such as a classifier trained on labeled activities or a post-hoc labeling of clusters. We instead align the sensor embeddings with the text embeddings of their captions in a shared latent space (\cref{sec:contrastive_alignment}), in the manner of contrastive vision--language pretraining \cite{clip_2021}. Windows then lie close to text that describes them, so that the learned representations can be queried directly with natural language, without labels or an intermediate interpretation step.

\subsubsection{Sensor Encoder}
\label{sec:sensor_encoder}

Following prior work on Transformer encoders for smart-home event sequences \cite{karpekov2025discover, transformers_for_smarthome2025, hiremath2022bootstrapping}, each event $(s_j, v_j, t_j)$ of a window is mapped to a token embedding $\mathbf{x}_j \in \mathbb{R}^d$, the sum of learned embeddings of its sensor $s_j$, its value $v_j$, and the room in which $s_j$ is installed. The event tokens are preceded by three special tokens: a \texttt{[CLS]} token that summarizes the window, a \texttt{[TOD]} token for the time of day of $t^0_i$ (one of six periods, from early morning to after midnight), and a \texttt{[DOW]} token for the day of the week. The sequence
\[
\big[\,\texttt{[CLS]},\ \texttt{[TOD]},\ \texttt{[DOW]},\ \mathbf{x}_1, \dots, \mathbf{x}_{L_i}\,\big]
\]
passes through a Transformer encoder with relative position biases \cite{press2021train}. The window embedding $e_S \in \mathbb{R}^d$ is a linear projection of the average of the final \texttt{[CLS]} state and the mean of the final token states.

\subsubsection{Text Encoder}
\label{sec:text_encoder_details}

Captions are encoded by a pretrained text encoder whose weights stay frozen, followed by a small learnable projection head: $e_T = \text{Proj}(\text{Encoder}(c_i)) \in \mathbb{R}^d$. We use the text encoder of CLIP \cite{clip_2021}, chosen in a preliminary study that compared several pretrained text encoders on one of the smart-home datasets (\cref{sec:implementation_details}). Freezing the encoder serves two purposes: the template captions are too repetitive to fine-tune a language model without it overfitting to their phrasing, and keeping the encoder frozen preserves the language knowledge it acquired during pretraining on a far larger and more diverse corpus of image--text pairs. This allows \ToolName{} to generalize to queries whose wording falls outside the distribution of the training captions.

\subsubsection{Alignment Training}
\label{sec:contrastive_alignment}

Inspired by vision--language models that combine cross-modal contrastive alignment with masked modeling \cite{albef2021, flava2022, blip2022}, and by smart-home models that learn sequence representations by masking sensor events \cite{fiori2026domusfm, karpekov2025discover}, we train the sensor encoder and the text projection with two objectives.

The first aligns the two modalities. For a batch $\mathcal{B}$ of windows and their sampled captions, the contrastive InfoNCE loss \cite{oord2019representation} from sensor to text is
\begin{equation}
    \mathcal{L}_{S\rightarrow T} = -\frac{1}{|\mathcal{B}|} \sum_{i \in \mathcal{B}} \log \frac{\exp(\text{sim}(e_S^i, e_T^i) / \tau)}{\sum_{j \in \mathcal{B}} \exp(\text{sim}(e_S^i, e_T^j) / \tau)},
    \qquad
    \mathcal{L}_{\text{align}} = \mathcal{L}_{S\rightarrow T} + \mathcal{L}_{T\rightarrow S},
    \label{eq:loss_st}
\end{equation}
where $\text{sim}$ is cosine similarity, $\tau$ is a learnable temperature, and $\mathcal{L}_{T\rightarrow S}$ is defined analogously. It pulls each window toward its own caption and away from the other captions in the batch.

The second objective learns representations from the structure of the event sequences themselves. We mask a subset of event tokens and train the encoder to predict the sensor, value, and room of each masked event from the surrounding events, using a cross-entropy loss $\mathcal{L}_{\text{MLM}}$.
Following \citet{joshi2020spanbert}, we hide contiguous spans of events rather than single events. Motion sensors fire in \textsc{on}/\textsc{off} pairs and often repeat, so when tokens are masked independently, a hidden event can usually be recovered by copying its immediate neighbors, which makes the objective nearly trivial. Masking a contiguous span forces the encoder to attend to the wider context of the sequence, inferring the missing events from the resident's movement before and after the span. The final objective is
\begin{equation}
    \mathcal{L}_{\text{final}} = \mathcal{L}_{\text{align}} + \lambda \mathcal{L}_{\text{MLM}}, \quad \lambda = 0.5.
    \label{eq:loss_final}
\end{equation}

\paragraph{Indexing.}
After training, every window of the home's record is encoded once by the sensor encoder. Writing $e_{W_i}$ for the embedding $e_S$ of window $W_i$, the home's \emph{window embedding index} is
\begin{equation}
\mathbf{E}_D = [\,e_{W_1}, \dots, e_{W_N}\,]^\top \in \mathbb{R}^{N \times d}.
\label{eq:index}
\end{equation}

\subsection{Analysis Planning}
\label{sec:query_processing}

A question about a resident's daily life is rarely a single retrieval query. It may refer to several behaviors, to a time of day, or to a change over time, and its answer depends on what this particular home's sensors can observe. Translating such a question into retrievable behaviors requires common-sense knowledge of daily living, which the embedding model does not provide. \ToolName{} therefore uses a large language model (LLM) as a \emph{planner} $\pi$: a single LLM call with a fixed output schema that decomposes the question into observable concepts, grounded in the home's instrumentation.

\paragraph{Inputs.}
The planner receives the question $Q_{\text{user}}$ verbatim and a description of the home, its \emph{sensor inventory} $\mathcal{M}$: for each sensor, its room, type, and a short description of what it monitors (e.g., a motion sensor above the dining table, or a contact sensor on the front door); the date span of the recording; the six time-of-day periods used by the encoder; and a few example training captions, so that the queries it writes use the same vocabulary the encoder was aligned to. The planner is told what ambient sensors can and cannot observe: presence, dwell time, movement between rooms, and door use, but not posture, other objects, appliance use, lock state, or hand actions.

\paragraph{The analysis plan.}
The planner returns a plan $P = (\mathcal{S}, \{C_k\}_{k=1}^{K}, \mathcal{A})$ consisting of a date scope $\mathcal{S}$ (relative terms such as ``recently'' are resolved against the end of the recording), a set of concepts $C_k$, one for each behavior the question refers to, and the analyses $\mathcal{A}$ to run on them, such as a trend over time, the typical time of day, or a comparison between periods. For the running example, the planner decomposes ``routine'' into five daily anchors, wake-up, breakfast, first outing, lunch, and dinner, and requests their timing: when each first occurs every day and whether that time shifts over the recording. Behaviors that recur at different times of day, such as the three meals, become one concept per occurrence. The plan also states the planner's interpretation of the question and its caveats, such as reliance on a proxy behavior. Each concept $C_k = (\mathcal{Q}_k, F_k, \delta_k)$ has three parts:
\begin{itemize}
    \item \textbf{Retrieval queries} $\mathcal{Q}_k$: one to six short sentences in the style of the training captions, each describing one observable place or pattern of movement rather than consisting only of an activity name, e.g., \textit{``The resident stayed in kitchen and dining with notable eating at dining table in the morning''} for breakfast. The time of day is written into the query, since the encoder is conditioned on it (\cref{sec:sensor_encoder}).
    \item \textbf{Filters} $F_k$: hard constraints applied to candidate windows, used only when they are part of the behavior's definition: time of day (breakfast must start between 5 and 11~a.m.), day of week, a room the window must visit, or a sensor that must fire (the first outing requires the front or garage door contact to open).
    \item \textbf{Detectability} $\delta_k$: whether the home's sensors can observe the behavior. Some behaviors are observable only through a proxy, which the plan names: eating, for instance, is approximated by presence in the kitchen and dining area. Others cannot be observed at all: for \textit{``Is she staying hydrated?''}, no sensor observes drinking, so the concept is marked $\delta_k = 0$, receives no queries, and \ToolName{} explains that the question cannot be answered in this home rather than substituting another sensor.
\end{itemize}
The planner's prompt is given in \cref{sec:app_prompts}, and further details of the plan in \cref{sec:app_analyst_method}.

\subsection{Retrieval and Reporting}
\label{sec:retrieval_strategy}

Given a plan, \ToolName{} retrieves the matching windows for each detectable concept, turns them into a small set of daily measurements and statistical tests, and passes these to a second LLM call that writes the answer.

\subsubsection{Filtered Retrieval}
\label{sec:filtered_retrieval}

For each detectable concept $C_k$, let $D_{\mathcal{S}} \subseteq D$ be the windows within the date scope $\mathcal{S}$. Each retrieval query $q \in \mathcal{Q}_k$ is encoded by the frozen text encoder and the trained projection head into $e_q$, and a window matches the concept if it satisfies the concept's filters $F_k$ and its embedding $e_{W_i}$ from the index $\mathbf{E}_D$ (\cref{eq:index}) is close enough to any of the concept's queries:
\begin{equation}
R(C_k) = \Big\{ W_i \in D_{\mathcal{S}} \;\Big|\; W_i \text{ satisfies } F_k \text{ and } \max_{q \in \mathcal{Q}_k} \text{sim}(e_q, e_{W_i}) \geq \gamma \Big\},
\label{eq:concept_retrieval}
\end{equation}
where $\gamma$ is a similarity threshold (\cref{sec:implementation_details}). We call $R(C_k)$ the concept's \emph{matched windows}. Unlike top-$k$ retrieval, thresholding returns every matching window over the whole recording, so the number of matches can grow or shrink from day to day, which is what the next step measures. For breakfast in the running example, $R(C_k)$ contains the morning kitchen and dining windows across all recorded days.

\subsubsection{Behavioral Measurement}
\label{sec:measurement}

Matched windows are individual minutes of sensor activity, whereas a question about daily life concerns patterns across days. The measurement step bridges the two with fixed code rather than the LLM: it computes how much and when a behavior occurs on each day and tests how these daily values change (\cref{sec:app_analyst_method} gives the full procedure).

\paragraph{How much.}
For each day, \emph{matched minutes} is the time covered by matched windows, merging overlaps, and \emph{sessions} are runs of matched windows separated by at most two minutes by default (the plan can widen this gap for longer activities such as meals). A matched minute is a minute of activity that resembles the behavior, not a measured duration of the behavior itself.

\paragraph{When.}
For timing concepts, each day's first (or last) occurrence of the behavior is extracted as a clock time, e.g., the first time the resident leaves the bedroom for wake-up. Days start at 4~a.m., so that activity at 1~a.m. belongs to the preceding night.

\paragraph{Change over time.}
When the plan requests it, a trend in the daily values is tested with Kendall's rank correlation and reported as significant when $p < 0.05$, and the last third of the recording is compared with the first with a Mann--Whitney $U$ test. In the running example, this distinguishes a breakfast that moves steadily earlier from a lunch time that only fluctuates. Questions that do not concern change, such as \textit{``Did she eat today?''}, request only amounts and timing over the relevant period.

\noindent Together, these measurements and test results form the \emph{statistics} $\Sigma_k$ of each concept.

\subsubsection{Report Generation}
\label{sec:reporting}

The \emph{reporter} $r$ is the second and final LLM call. It receives the question, the plan, and the statistics $\Sigma_k$, and returns a one-sentence answer, a short explanation, and a list of findings, each a single claim about one concept (e.g., \textit{``Breakfast shifted earlier over the observation period''}). The reporter may use only numbers that appear in the statistics, which is checked automatically, and may describe a change as an increase, decrease, or shift only when the corresponding test is significant. For concepts marked undetectable, it explains why the question, or that part of it, cannot be answered in this home. Its prompt is given in \cref{sec:app_prompts}.
\section{Implementation Details}
\label{sec:implementation}

\subsection{Data}
\label{sec:data}

Answering caregiver questions requires recordings that cover the ordinary lives of residents over many weeks, both to describe how behaviors occur and to observe whether they change. The ideal evaluation would be a deployment in which residents and their caregivers use \ToolName{} directly; as a first step, we evaluate it on recordings from real, lived-in homes that are publicly available and also annotated with activities of daily living, which we use in our retrieval benchmark. The CASAS datasets \cite{cook2013casas}, widely used in smart-home research, meet these conditions. We use three CASAS homes: Milan and Aruba (one resident each) and Cairo (two residents). Only binary motion and contact sensors are used (Milan: 28 motion and 3 contact sensors; Aruba: 31 and 3; Cairo: 27 motion sensors and no contact sensors); temperature readings are discarded. Streams are segmented into 60-second windows with a 30-second stride, keeping windows with at least three events. Calendar days are randomly assigned to training, validation, and test partitions in a 70/10/20 ratio, giving 30,661 / 3,967 / 8,201 windows for Milan, 100,713 / 14,460 / 28,398 for Aruba, and 32,144 / 3,127 / 10,684 for Cairo. Each home's longitudinal index is the label-free concatenation of all partitions: 42,829 windows (50 days) for Milan, 143,571 (220 days) for Aruba, and 45,955 (57 days) for Cairo. Sensor rooms, types, and inventory descriptions come from the CASAS metadata \cite{cook2013casas} and previous work \cite{thukral2025layout, karpekov2025discover}.

\subsection{Model and Training}
\label{sec:implementation_details}

\ToolName is implemented in PyTorch. The sensor encoder is a 4-layer Transformer \cite{vaswani2017attention} with 8 heads, $d = 512$, feed-forward width 2,048, dropout 0.2, and ALiBi positional bias \cite{press2021train}. Each event token is the sum of learned sensor, value, and room embeddings.
The caption generator produces four variants per window.
Captions are embedded once with the frozen text tower of CLIP ViT-B/32 \cite{clip_2021} (end-of-text pooled output, 512-d); the text projection head is a two-layer MLP (512--512--512, GELU, dropout 0.1), and the sensor side uses a linear projection, both followed by $\ell_2$ normalization. We selected this encoder with a text-only probe prior to alignment training: captions of CASAS Milan \cite{cook2013casas} training windows were embedded by each candidate encoder and assigned by cosine 1-NN to activity-label prototypes following \citet{dhekane2025thou}, and the assignments were scored against the CASAS annotations. Among CLIP, DistilRoBERTa \cite{sanh2019distilbert}, GTE-base \cite{li2023gte}, EmbeddingGemma-300M \cite{vera2025embeddinggemma}, and Llama-Embed-Nemotron-8B \cite{babakhin2025llamaembednemotron8buniversaltextembedding}, CLIP obtained the highest macro $F_1$ and weighted $F_1$ scores.

Training uses AdamW (learning rate $3\times10^{-4}$, $\beta = (0.9, 0.98)$, weight decay 0.01), 10\% linear warmup then cosine decay, gradient clipping at 1.0, batch size 256, mixed precision, and 200 epochs on a single NVIDIA RTX 4090; the final checkpoint is used. The contrastive temperature is a learnable log-parameter initialized at 0.07. Masked modeling uses span masking (span-seed probability 0.3, mean span length 4) over the sensor, value, and room fields with the standard 80/10/10 replacement scheme; context tokens are never masked.

The similarity threshold $\gamma$ is set separately for each home by sweeping cosine cutoffs on the test partition and scoring label-prototype retrieval against the CASAS annotations; the values and selection procedure are given in Appendix~\ref{sec:app_analyst_method}. Using held-out labels to set this threshold is a limitation of the present system; a deployable system would need to determine such a similarity threshold automatically.
The planner and reporter use Gemini 3.1 Pro (\texttt{gemini-3.1-pro-preview} \cite{gemini3pro2026}; structured JSON output, thinking level \texttt{high}, temperature 1.0). The planner inventory includes six example training captions per home, drawn with a fixed seed. Responses are cached by a hash of model, prompts, schema, and sampling settings, so an evaluated run replays offline; retrieval, measurement, and figures are deterministic.
\section{Results}
\label{sec:results}

\ToolName{} is designed to answer questions that people ask about someone living in an instrumented home, using evidence drawn from that home's own sensor data. We evaluate it against two claims. Our \textbf{first claim} is that 
\emph{\ToolName{} turns an informal question about a resident's daily life into an answer grounded in the home's data, or into a justified refusal when the home's sensors cannot answer it}.
We test this claim at each of the pipeline's four stages, asking: (1)~Is the question answerable with this home's sensors? (2)~Is each retrieval query relevant to the question? (3)~Does each retrieved window show the intended behavior? (4)~Is each finding supported by the computed statistics? Our \textbf{second claim} is that \emph{grounding language in each home's sequential sensor data makes retrieval more reliable than relying on text descriptions of that data alone}.

The two claims require two types of evidence. Questions about a resident's past behavior have no ground truth. Whether a question is answerable in a given home, or whether a proxy behavior is an acceptable answer to it, is a matter of judgment. In \cref{sec:results_analyst}, we therefore evaluate the full pipeline with human raters, who assess each step independently on questions collected from caregivers. Human review, however, covers a limited number of questions and measures only the precision of what the system returns. To test retrieval at scale and against an independent reference, in \cref{sec:evals_retrieval} we use the activity annotations of the CASAS datasets, querying each annotated activity with a natural-language description and comparing \ToolName{} with text-only retrieval over generated captions of the same windows. Together, the two evaluations cover the system from the user's question down to the individual sensor windows that support each answer.

\subsection{Answering Questions About Daily Life}
\label{sec:results_analyst}

\begin{table*}[t]
\centering
\caption{Nine of the 29 caregiver questions. For each question and home, \ToolName{} either analyzes the question ($\checkmark$) or declines it ({\color{black!50}$\times$}) because the home's sensors cannot observe the behavior, and explains why. The same question can be analyzable in one home and not another: only Cairo has sensors on its stairs. The last row counts all 29 questions. The full list is in Table~\ref{tab:analyst_questions_all}.}
\label{tab:analyst_questions}
\small
\newcommand{\yes}{$\checkmark$}
\newcommand{\no}{{\color{black!50}$\times$}}
\setlength{\tabcolsep}{4pt}
\renewcommand{\arraystretch}{1.08}
\begin{tabular}{@{}c >{\raggedright\arraybackslash}p{\dimexpr\linewidth-7.6cm\relax} ccc@{}}
\toprule
 & \textbf{Caregiver's Question} & \textbf{Milan} & \textbf{Aruba} & \textbf{Cairo} \\
\midrule
\multirow{7}{*}{\rotatebox{90}{occurrence}} & Does she ever leave the front door open? & \yes & \yes & \no \\
 & Is she staying hydrated? {\scriptsize\color{black!55}(no sensor observes drinking)} & \no & \no & \no \\
 & Is she getting a good amount of sleep each night? & \yes & \yes & \yes \\
 & Is she struggling to go up and down stairs? & \no & \no & \yes \\
 & Has she had any recent falls? & \no & \no & \no \\
 & Is she up and about at night other than bathroom visits? & \yes & \yes & \yes \\
 & \ldots & & & \\
\midrule
\multirow{4}{*}{\rotatebox{90}{change}} & Has there been a noticeable change in her appetite? & \yes & \yes & \yes \\
 & Has her routine changed in a major way? & \yes & \yes & \yes \\
 & Has her morning wake-up time shifted? & \yes & \yes & \yes \\
 & \ldots & & & \\
\midrule
 & \textbf{All 29 questions} & \begin{tabular}[t]{@{}c@{}}19 \yes\\10 \no\end{tabular} & \begin{tabular}[t]{@{}c@{}}19 \yes\\10 \no\end{tabular} & \begin{tabular}[t]{@{}c@{}}14 \yes\\15 \no\end{tabular} \\
\bottomrule
\end{tabular}
\end{table*}

This section tests our first claim on questions that real caregivers ask about a family member living at home. Such questions typically concern routines and how they change over weeks or months, and some concern behaviors that no ambient sensor can observe. Answering them requires a system to decompose each question into what the home can measure, to say clearly when it cannot, and to ground its answer in the home's historical data. We collected these questions from caregivers independently of the system's design and used them unchanged, so the evaluation reflects what caregivers want to know rather than what \ToolName{} was built to answer.

\begin{figure}
    \centering
        \includegraphics[width=1.0\linewidth]{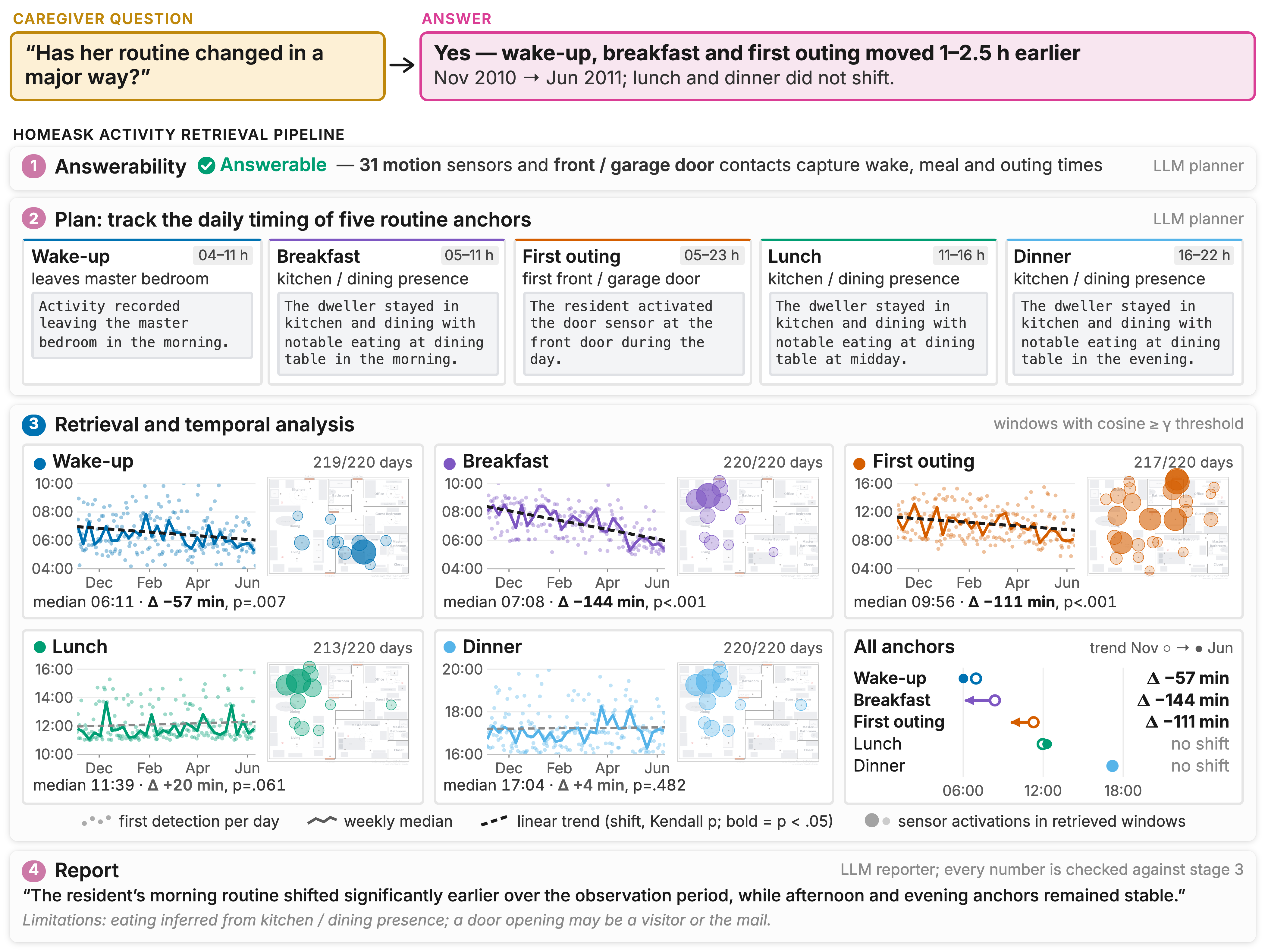}
        \Description{A dashboard showing HomeAsk's answer to the caregiver question "Has her routine changed in a major way?" in the Aruba home. The answer at the top reads: yes, wake-up, breakfast, and first outing moved 1 to 2.5 hours earlier from November 2010 to June 2011, while lunch and dinner did not shift. Step 1 marks the question as answerable because 31 motion sensors and the front and garage door contacts capture wake, meal, and outing times. Step 2 shows the plan: five routine anchors (wake-up, breakfast, first outing, lunch, and dinner), each with a time window, a location, and a text query. Step 3 shows one time-series plot per anchor of its first daily detection over seven months, with weekly medians, a linear trend line, and a small floor plan of the sensor activations in the retrieved windows. Wake-up moved 57 minutes earlier (p = 0.007), breakfast 144 minutes earlier (p < 0.001), and first outing 111 minutes earlier (p < 0.001), while lunch (+20 minutes, p = 0.061) and dinner (+4 minutes, p = 0.482) did not shift significantly. A summary panel compares all anchors from November to June. Step 4 shows the LLM report, which states that the morning routine shifted significantly earlier while afternoon and evening anchors remained stable, and lists limitations: eating is inferred from kitchen and dining presence, and a door opening may be a visitor or the mail.}
          \caption{
        \ToolName{} answering a caregiver question about a resident of the Aruba home. It (1) confirms the home's sensors can answer the question, (2) breaks ``routine'' into five daily anchors (e.g., \textit{``wake-up''}, \textit{``lunch time''}) with a text query for each, (3) retrieves the matching sensor activity and tracks when each anchor occurs over seven months, and (4) reports the answer: her mornings shifted 1--2.5 hours earlier, while lunch and dinner stayed the same.
    }
    \label{fig:routine_change_dashboard}
\end{figure}

\paragraph{Setup.}
To collect questions, we interviewed three current or former caregivers (two women and one man, aged 44--56) whose aging family member lives in another city.\footnote{The study protocol was reviewed by the Institutional Review Board and determined to be exempt under 45 CFR 46.104(d)(2).} Each interview lasted approximately 20 minutes. Each participant was first shown the floor plans of the Milan, Aruba, and Cairo homes with their sensor layouts and was told how smart-home sensors work. They were then asked to imagine that their family member's home was similarly instrumented. Finally, participants were prompted to think about life events that had occurred over the past several weeks and to list questions they would want such a system to answer for them as remote caregivers. The interviews were transcribed, all questions were extracted in post-processing, and near-duplicates were merged. This process resulted in a total of 29 questions: 23 \emph{occurrence-focused} questions (e.g., \textit{``Is she staying hydrated?''}) and 6 \emph{change-focused} questions (e.g., \textit{``Has her morning wake-up time shifted?''}). \Cref{tab:analyst_questions} shows a selection of nine questions; the full list is provided in \cref{tab:analyst_questions_all} in Appendix~\ref{sec:app_analyst_questions}.
We ran each question for all three CASAS homes (Milan, Aruba, and Cairo). The planner either produced an analysis or declined it for that home, analyzing 19 of the 29 questions in Milan, 19 in Aruba, and 14 in Cairo.
For analyzed questions, the system produced a report, a list of findings, and a figure. Three independent raters, none of them authors, evaluated every step of the pipeline: (1) whether the question is answerable with the home's sensors; (2) whether each retrieval query is relevant to the question; (3) whether each retrieved window shows the described behavior, using a floor-plan replay tool \cite{karpekov2025visar}; and (4) whether each finding is supported by the retrieved and computed statistics. Items were scored by majority vote. We provide the detailed protocol, scoring rules, and supplemental details in Appendix~\ref{sec:app_analyst_review}.

\Cref{fig:routine_change_dashboard} shows \ToolName{}'s output for the running example of \cref{sec:architecture}, \textit{``Has her routine changed in a major way?''}, in the Aruba home. The planner judged the question answerable through the timing of five daily anchors (wake-up, breakfast, first outing, lunch, and dinner), retrieved each anchor's matched windows, and tracked its first daily occurrence over the seven-month recording. The report answers that the morning anchors (wake-up, breakfast, and first outing) shifted 1 to 2.5 hours earlier, while lunch and dinner did not change, and states its limitations: eating is inferred from kitchen and dining presence, and a door opening may come from a visitor rather than the resident. The metrics that follow evaluate each of these steps, from the answerability decision to the final findings, across all 87 question--home pairs.

\paragraph{Results.}

\begin{figure}
    \centering
        \includegraphics[width=.9\linewidth]{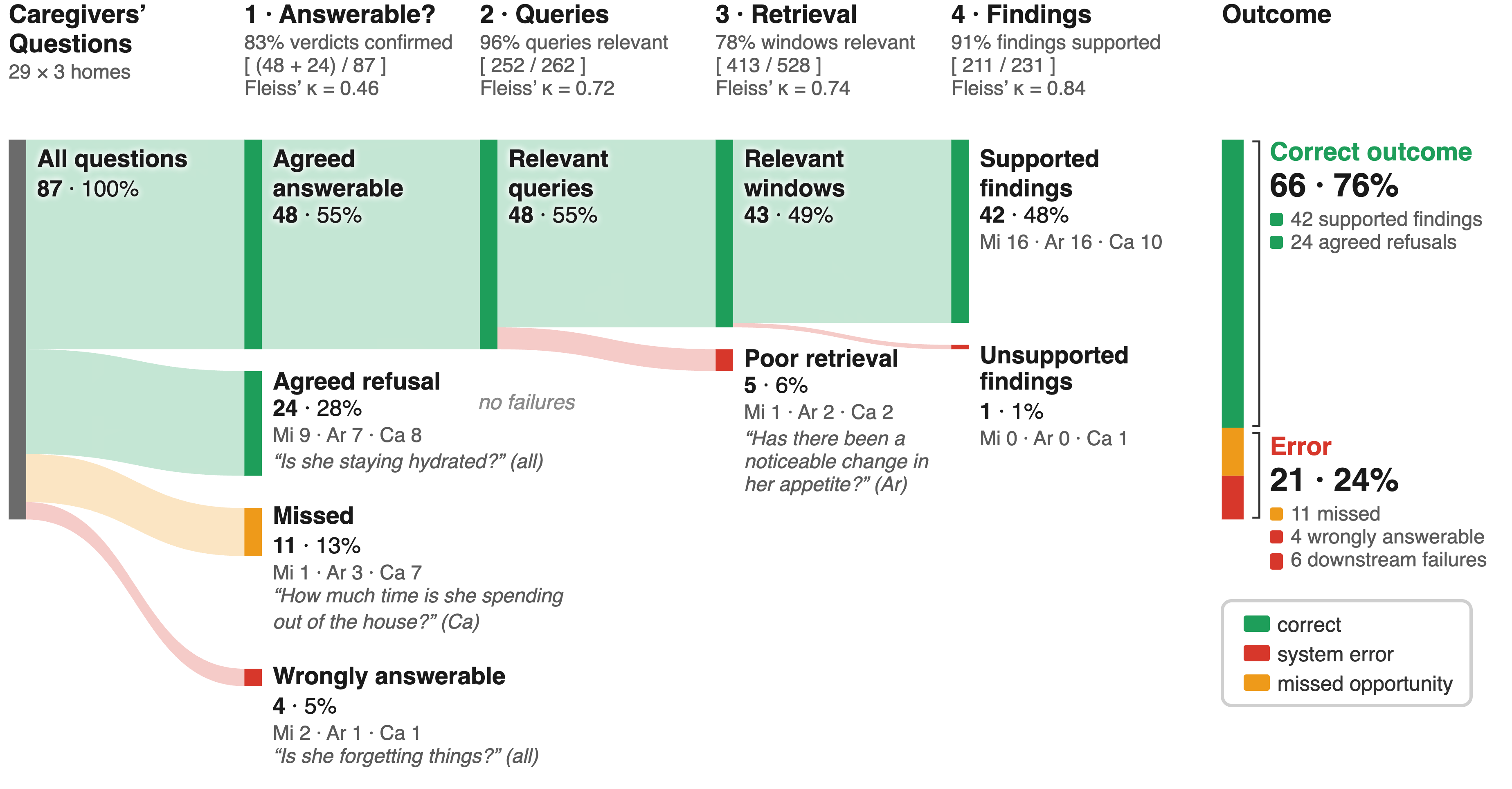}
        \Description{A flow diagram that follows 87 caregiver question--home pairs (29 questions times 3 homes) through four review steps to an outcome. Step 1, answerability (83\% of verdicts confirmed, Fleiss' kappa 0.46), splits them into 48 agreed answerable (55\%), 24 agreed refusals (28\%), 11 missed questions that HomeAsk declined but raters considered answerable (13\%), and 4 wrongly answerable questions (5\%). Step 2, queries (96\% of queries relevant, kappa 0.72), passes all 48 answerable questions with no failures. Step 3, retrieval (78\% of windows relevant, kappa 0.74), keeps 43 questions with relevant windows and loses 5 to poor retrieval. Step 4, findings (91\% of findings supported, kappa 0.84), ends with 42 questions with supported findings and 1 with unsupported findings. Per-home counts for Milan, Aruba, and Cairo and an example question are given for each branch. The outcome column on the right shows 66 correct outcomes (76\%), made up of 42 supported findings and 24 agreed refusals, and 21 errors (24\%), made up of 11 missed questions, 4 wrongly answerable questions, and 6 downstream failures.}
        \caption{Three independent raters followed each of 87 caregiver question--home pairs (29 questions in each of Milan, Aruba, and Cairo) through the four steps of \ToolName{} (majority vote). \ToolName{} reached a correct outcome for 66 pairs (76\%): findings the raters judged supported for 42, and a refusal they agreed with for 24. Of the 21 errors, 15 occur at the answerability decision, mostly questions \ToolName{} declined that raters considered answerable (11), while 6 occur downstream in retrieval or reporting. At step~1, raters judged answerability without seeing \ToolName{}'s decision. Column headers give item-level rates and Fleiss' $\kappa$; Mi (Milan), Ar (Aruba), and Ca (Cairo) give per-home counts.}
    \label{fig:raters_funnel}
\end{figure}

\Cref{fig:raters_funnel} follows each of the 87 question--home pairs through the pipeline. At the answerability step, \ToolName{} and the raters agreed on 72 pairs: 24 questions were declined and the raters concurred, and 48 were accepted by both sides. The two disagreed on 15: 11 questions were declined that the raters considered answerable (e.g., \textit{``How much time is she spending out of the house?''} in Cairo), and 4 were analyzed that the raters considered unanswerable (e.g., \textit{``Is she forgetting things?''}). Of the 48 agreed-answerable questions, all had relevant retrieval queries, 43 retrieved windows that showed the described behavior, and 42 produced findings the raters judged correct. Taking the raters' judgment as ground truth, 87.5\% (42/48) of the questions that both \ToolName{} and the raters considered answerable ended in supported findings, as did 71\% (42/59) of all questions the raters considered answerable. Once a question was accepted, its queries, retrieved windows, and findings mostly passed review; most failures came from misjudging what the home's sensors and layout can observe.

\begin{table*}[t]
\centering
\caption{Item-level ratings of each step of \ToolName{} by three independent raters (majority vote; yes\,/\,decided per cell). Raters judged 96\% of retrieval queries relevant, against 10\% of the decoy queries mixed among them, and 82\% of top-ranked retrieved windows as showing the intended behavior, against 5\% of low-similarity windows. Agreement on answerability is lower: raters agreed with 92\% of the questions \ToolName{} accepted but only 69\% of those it declined (53\% in Cairo, which has motion sensors only). Precision also drops from top-ranked to randomly drawn matched windows (82\% vs.\ 70\%). Step~3 rates four top-ranked, two random above-threshold, and two low-similarity windows per concept; rows marked $^{\downarrow}$ are controls and should be low. Fleiss' $\kappa$ is computed over items decided by all three raters, including controls.}
\label{tab:analyst_review}
\small
\renewcommand{\arraystretch}{1.05}
\setlength{\tabcolsep}{0pt}
\begin{tabular}{@{}>{\raggedright\arraybackslash}p{0.44\linewidth}>{\columncolor{black!5}\centering\arraybackslash}p{0.14\linewidth}*{3}{w{c}{0.14\linewidth}}@{}}
\toprule
\textbf{Pipeline Step} & \textbf{All} & \textbf{Milan} & \textbf{Aruba} & \textbf{Cairo} \\
\midrule
\textbf{1\,$\cdot$\,Answerable?}\enspace{\footnotesize\textit{Can this home's sensors answer the question?}} & & & & \\
\textbf{Agreed with \ToolName{}} & \mbox{\textbf{82.8\%}\hspace{0.15em}{\tiny(72/87)}} & \mbox{\textbf{89.7\%}\hspace{0.15em}{\tiny(26/29)}} & \mbox{\textbf{86.2\%}\hspace{0.15em}{\tiny(25/29)}} & \mbox{\textbf{72.4\%}\hspace{0.15em}{\tiny(21/29)}} \\
\hspace*{0.6em}on accepted questions & \mbox{92.3\%\hspace{0.15em}{\tiny(48/52)}} & \mbox{89.5\%\hspace{0.15em}{\tiny(17/19)}} & \mbox{94.7\%\hspace{0.15em}{\tiny(18/19)}} & \mbox{92.9\%\hspace{0.15em}{\tiny(13/14)}} \\
\hspace*{0.6em}on declined questions & \mbox{68.6\%\hspace{0.15em}{\tiny(24/35)}} & \mbox{90.0\%\hspace{0.15em}{\tiny(9/10)}} & \mbox{70.0\%\hspace{0.15em}{\tiny(7/10)}} & \mbox{53.3\%\hspace{0.15em}{\tiny(8/15)}} \\
\hspace*{0.6em}Fleiss' $\kappa$ & 0.46 & 0.67 & 0.43 & 0.30 \\
\arrayrulecolor{black!15}\hline\arrayrulecolor{black}
\textbf{2\,$\cdot$\,Queries}\enspace{\footnotesize\textit{Is the retrieval query relevant?}} & & & & \\
\textbf{Relevant queries} & \mbox{\textbf{96.2\%}\hspace{0.15em}{\tiny(252/262)}} & \mbox{\textbf{94.3\%}\hspace{0.15em}{\tiny(83/88)}} & \mbox{\textbf{100.0\%}\hspace{0.15em}{\tiny(94/94)}} & \mbox{\textbf{93.8\%}\hspace{0.15em}{\tiny(75/80)}} \\
\hspace*{0.6em}Decoy queries$^{\downarrow}$ & \mbox{10.0\%\hspace{0.15em}{\tiny(9/90)}} & \mbox{10.0\%\hspace{0.15em}{\tiny(3/30)}} & \mbox{10.0\%\hspace{0.15em}{\tiny(3/30)}} & \mbox{10.0\%\hspace{0.15em}{\tiny(3/30)}} \\
\hspace*{0.6em}Fleiss' $\kappa$ & 0.72 & 0.72 & 0.68 & 0.77 \\
\arrayrulecolor{black!15}\hline\arrayrulecolor{black}
\textbf{3\,$\cdot$\,Retrieval}\enspace{\footnotesize\textit{Does the retrieved window show the behavior?}} & & & & \\
\textbf{Relevant windows} & \mbox{\textbf{78.2\%}\hspace{0.15em}{\tiny(413/528)}} & \mbox{\textbf{78.3\%}\hspace{0.15em}{\tiny(141/180)}} & \mbox{\textbf{78.6\%}\hspace{0.15em}{\tiny(151/192)}} & \mbox{\textbf{77.6\%}\hspace{0.15em}{\tiny(121/156)}} \\
\hspace*{0.6em}$\hookrightarrow$\,Top-ranked windows & \mbox{82.1\%\hspace{0.15em}{\tiny(289/352)}} & \mbox{85.8\%\hspace{0.15em}{\tiny(103/120)}} & \mbox{82.8\%\hspace{0.15em}{\tiny(106/128)}} & \mbox{76.9\%\hspace{0.15em}{\tiny(80/104)}} \\
\hangindent=1.9em\hspace*{0.6em}$\hookrightarrow$\,Random windows within threshold & \mbox{70.5\%\hspace{0.15em}{\tiny(124/176)}} & \mbox{63.3\%\hspace{0.15em}{\tiny(38/60)}} & \mbox{70.3\%\hspace{0.15em}{\tiny(45/64)}} & \mbox{78.8\%\hspace{0.15em}{\tiny(41/52)}} \\
\hspace*{0.6em}Low-similarity windows$^{\downarrow}$ & \mbox{4.5\%\hspace{0.15em}{\tiny(8/176)}} & \mbox{3.3\%\hspace{0.15em}{\tiny(2/60)}} & \mbox{4.7\%\hspace{0.15em}{\tiny(3/64)}} & \mbox{5.8\%\hspace{0.15em}{\tiny(3/52)}} \\
\hspace*{0.6em}Fleiss' $\kappa$ & 0.74 & 0.74 & 0.72 & 0.77 \\
\arrayrulecolor{black!15}\hline\arrayrulecolor{black}
\textbf{4\,$\cdot$\,Findings}\enspace{\footnotesize\textit{Is the finding supported?}} & & & & \\
\textbf{Supported findings} & \mbox{\textbf{91.3\%}\hspace{0.15em}{\tiny(211/231)}} & \mbox{\textbf{92.3\%}\hspace{0.15em}{\tiny(72/78)}} & \mbox{\textbf{93.3\%}\hspace{0.15em}{\tiny(83/89)}} & \mbox{\textbf{87.5\%}\hspace{0.15em}{\tiny(56/64)}} \\
\hspace*{0.6em}Fleiss' $\kappa$ & 0.84 & 0.78 & 0.90 & 0.86 \\
\bottomrule
\end{tabular}
\end{table*}

\cref{tab:analyst_review} gives a more detailed breakdown at the level of individual items: queries, retrieved windows, and findings. To check that raters judged each item on its content rather than accepting whatever the system showed them, we mixed two kinds of controls, unmarked, into the items they rated. In step~2, each question received a \emph{decoy query}: a training caption whose embedding is among the least similar to that question's actual retrieval queries. In step~3, each concept received two \emph{low-similarity windows}. Raters should reject both, so their acceptance rates measure how attentive the raters were, and the gap between real items and controls shows how much the system's choices differ from irrelevant ones. Raters judged 96\% of the 262 retrieval queries relevant to their question, against 10\% (9 of 90) of the decoy queries. Of the retrieved windows, 82\% of the top-ranked and 70\% of randomly drawn matches were judged to show the described behavior, against 5\% of the low-similarity windows. Both gaps are large, indicating that the planner's queries and the retrieved windows were accepted on their content rather than by default. Of 231 decided findings, 91\% were supported by the statistics shown. Inter-rater agreement (Fleiss' $\kappa$ \cite{kappas}), computed over all items including controls, was 0.46 for answerability, 0.72 for query relevance, 0.74 for window judgments, and 0.84 for findings.

Of the 21 errors shown in \cref{fig:raters_funnel}, 15 occur at the answerability decision rather than downstream. Eleven are \emph{missed} questions, which \ToolName{} declined but raters considered answerable; seven of these are in Cairo, which has motion sensors only, where the planner treated door state, time out of the home, and bathroom use as unobservable while raters judged them partly answerable from motion near the entrance and bathroom. Some misses are arguably correct: a contact sensor reports whether a door opened, not whether it was locked, yet raters, asked whether a question could be answered \emph{at least partly}, credited door events as partial evidence for the \textit{``unlocked''} questions. This is also the less harmful direction of error, since a declined question sends the user elsewhere, whereas an answer built on an unobservable behavior can mislead. The remaining four are \emph{wrongly answerable} questions, like \textit{``Is she forgetting things?''} in all three homes, for which the planner proposed and flagged a proxy that raters did not accept as an answer. Only six errors occur downstream: five at retrieval and one at findings.

\paragraph{Summary.}
These results show that \ToolName{} can turn an informal question about a resident's daily life into an answer grounded in months of sensor data. Across 87 question--home pairs, it reached a correct outcome in 76\% of cases, either a supported answer or a justified refusal. Once a question is accepted, the later steps perform well: the planner's queries and the retrieved windows were judged relevant far more often than the controls, and most reported findings were judged supported by the data. The remaining weakness lies upstream, in deciding what a particular home can observe, and it errs mostly on the side of caution, declining questions rather than answering ones it cannot support. Because that judgment depends on the details of each home's sensors and layout, giving the planner a richer description of the home, or letting the user confirm a proposed proxy, is the most direct path to answering more questions correctly.

\subsection{Retrieval Against Activity Annotations}
\label{sec:evals_retrieval}

The study in \cref{sec:results_analyst} evaluates \ToolName{} end to end, but it depends on human judgment and covers a limited number of questions. 
To measure retrieval at scale without costly new annotation, we use the existing activity labels of the CASAS datasets as an independent reference.
This evaluation also addresses a more basic question: is grounding in sensor data needed at all? Recent work represents smart-home sensor windows as text and relies on the knowledge of a language model to interpret them, without learning a sensor representation \cite{dhekane2025thou, civitarese2025_adl_llm}. If text alone captured the relevant structure, a sensor encoder would add cost without benefit. Our hypothesis is that text alone does not: a textual summary of a window discards the order, duration, and co-occurrence of events that distinguish activities sharing the same rooms and times, whereas an encoder trained on the event sequences of a particular home can retain them. We therefore compare retrieval over \ToolName{}'s sensor embeddings with retrieval over text descriptions of the same windows.

\paragraph{Setup.}
For each home, the retrieval index consists of the test-partition windows that fall within a single annotated activity. We query with one natural-language description per activity, written once in the style of the training captions (e.g., \textit{``Very brief nighttime bathroom visit occurring after midnight or in early morning during sleep hours''}) following \citet{dhekane2025thou}. Queries are not derived from labeled windows: annotations are used only to score the results, with a window counted as relevant when its activity matches the query. Following \citet{dhekane2025thou}, a fixed set of activities, most of them rare, is excluded (\cref{sec:appendix_detailed_retrieval}), leaving 11 activities in Milan, 9 in Aruba, and 8 in Cairo. \ToolName{} ranks windows by the cosine similarity between the query embedding and the window's sensor embedding. The text-only baselines rank the same windows by the similarity between the query and the window's generated caption: \emph{Pure CLIP} embeds both with the frozen CLIP text encoder, and \emph{CLIP + learned projection} additionally applies \ToolName{}'s trained text projection. All three methods share the same queries, the same captions, and the same index, so they differ only in how a window is represented. We report mean average precision (mAP) over the full ranking, precision at 10, 50, and 100 retrieved windows, and mean reciprocal rank (MRR), each macro-averaged over activities, together with the expected score of a random ranking. We treat mAP as the primary metric, since question answering in \ToolName{} depends on retrieving many relevant windows rather than a single best one, and test \ToolName{} against Pure CLIP with a two-sided exact Wilcoxon signed-rank test over activities, per home and pooled across homes.

\begin{table*}[t]
\centering
\caption{Text-to-sensor retrieval on CASAS test windows: mean average precision (mAP), precision at $k$ (P@$k$), and mean reciprocal rank (MRR), macro-averaged over
activities, for the Milan (Mi.), Aruba (Ar.), and Cairo (Ca.) homes and their mean (Avg., shaded).
Pure CLIP caption embeddings are the main baseline; Random gives a lower bound, and the CLIP + learned projection row shows the effect of adding \ToolName{}'s text projection to the baseline.
On average over homes, \ToolName{} outperforms Pure CLIP on every metric except MRR.
Bold marks the better of Pure CLIP and \ToolName{} in each column.
$^{*}$ ($p<0.05$) and $^{**}$ ($p<0.01$) mark significant improvements over the baseline
(two-sided exact Wilcoxon signed-rank test over activities; \cref{tab:retrieval_wilcoxon}); no metric favors Pure CLIP significantly.}
\label{tab:retrieval_quant}
\small
\resizebox{\textwidth}{!}{%
\begin{NiceTabular}{l|r!{\vrule}rrr||r!{\vrule}rrr|r!{\vrule}rrr|r!{\vrule}rrr||r!{\vrule}rrr}
\CodeBefore \rectanglecolor{black!5}{2-2}{6-2} \rectanglecolor{black!5}{2-6}{6-6} \rectanglecolor{black!5}{2-10}{6-10} \rectanglecolor{black!5}{2-14}{6-14} \rectanglecolor{black!5}{2-18}{6-18} \Body
\toprule
 & \multicolumn{4}{c||}{\textbf{mAP}} & \multicolumn{4}{c|}{\textbf{P@10}} & \multicolumn{4}{c|}{\textbf{P@50}} & \multicolumn{4}{c||}{\textbf{P@100}} & \multicolumn{4}{c}{\textbf{MRR}} \\
\cmidrule(lr){2-5}\cmidrule(lr){6-9}\cmidrule(lr){10-13}\cmidrule(lr){14-17}\cmidrule(l){18-21}
\textbf{Method} & Avg. & Mi. & Ar. & Ca. & Avg. & Mi. & Ar. & Ca. & Avg. & Mi. & Ar. & Ca. & Avg. & Mi. & Ar. & Ca. & Avg. & Mi. & Ar. & Ca. \\
\midrule
{\color{black!60}Random (chance)} & {\color{black!60}0.11} & {\color{black!60}0.09} & {\color{black!60}0.11} & {\color{black!60}0.13} & {\color{black!60}0.11} & {\color{black!60}0.09} & {\color{black!60}0.11} & {\color{black!60}0.12} & {\color{black!60}0.11} & {\color{black!60}0.09} & {\color{black!60}0.11} & {\color{black!60}0.12} & {\color{black!60}0.11} & {\color{black!60}0.09} & {\color{black!60}0.11} & {\color{black!60}0.12} & {\color{black!60}0.22} & {\color{black!60}0.20} & {\color{black!60}0.19} & {\color{black!60}0.27} \\
\midrule
Text only (Pure CLIP) & 0.40 & 0.39 & 0.48 & 0.33 & 0.59 & 0.55 & \textbf{0.66} & 0.56 & 0.51 & 0.52 & \textbf{0.59} & 0.41 & 0.48 & 0.52 & \textbf{0.55} & 0.38 & \textbf{0.77} & \textbf{0.89} & \textbf{0.77} & 0.65 \\
{\color{black!60}\quad$\hookrightarrow$ + learned projection} & {\color{black!60}0.37} & {\color{black!60}0.36} & {\color{black!60}0.43} & {\color{black!60}0.32} & {\color{black!60}0.56} & {\color{black!60}0.59} & {\color{black!60}0.54} & {\color{black!60}0.55} & {\color{black!60}0.49} & {\color{black!60}0.52} & {\color{black!60}0.52} & {\color{black!60}0.43} & {\color{black!60}0.46} & {\color{black!60}0.49} & {\color{black!60}0.51} & {\color{black!60}0.40} & {\color{black!60}0.81} & {\color{black!60}0.80} & {\color{black!60}0.81} & {\color{black!60}0.83} \\
\specialrule{0.10em}{\aboverulesep}{\belowrulesep}
\textbf{\ToolName} (ours) & \hspace*{-3pt}\textbf{0.51}\rlap{$^{**}$}\hspace{3pt} & \textbf{0.47}\rlap{$^{*}$} & \textbf{0.50} & \hspace*{-3pt}\textbf{0.54}\rlap{$^{**}$}\hspace{3pt} & \textbf{0.64} & \textbf{0.57} & 0.62 & \textbf{0.74} & \textbf{0.64}\rlap{$^{*}$} & \textbf{0.64} & 0.58 & \textbf{0.72}\rlap{$^{*}$} & \hspace*{-3pt}\textbf{0.63}\rlap{$^{**}$}\hspace{3pt} & \textbf{0.63} & \textbf{0.55} & \hspace*{-3pt}\textbf{0.70}\rlap{$^{**}$}\hspace{3pt} & 0.73 & 0.66 & 0.68 & \textbf{0.85} \\
\bottomrule
\end{NiceTabular}
}
\end{table*}

\paragraph{Results.}
\Cref{tab:retrieval_quant} reports the results. Averaged over the three homes, \ToolName{} reaches an mAP of 0.51, against 0.40 for Pure CLIP, 0.37 for CLIP + Learned Projection, and 0.11 for a random ranking. Pooled over all 28 activities, the advantage over Pure CLIP is significant for mAP ($p = 0.002$), P@50 ($p = 0.015$), and P@100 ($p = 0.006$; \cref{tab:retrieval_wilcoxon}). The learned projection does not improve text-only retrieval: Pure CLIP scores higher on mAP in every home, which indicates that \ToolName{}'s gain comes from the sensor representation rather than from the text side of the model.

The advantage grows with retrieval depth. At P@10, \ToolName{} and Pure CLIP are close (0.64 vs.\ 0.59); at P@100, \ToolName{} retrieves on average 63 relevant windows against 48 for Pure CLIP. The effect also differs by home. In Cairo, \ToolName{} improves mAP on all eight activities (0.54 vs.\ 0.33; $p = 0.008$, the smallest attainable with eight activities), and in Milan on nine of eleven (0.47 vs.\ 0.39; $p = 0.042$). In Aruba, the two are level (0.50 vs.\ 0.48; five of nine activities; $p = 0.82$), with Pure CLIP slightly ahead at P@10 and P@50 and tied at P@100. The largest gains are on activities that share rooms or fixtures with other activities and differ mainly in time of day or in the pattern of movement: Cairo's breakfast and lunch (mAP 0.61 vs.\ 0.25 and 0.64 vs.\ 0.36), work in all three homes (e.g., Cairo 0.48 vs.\ 0.14, Aruba 0.56 vs.\ 0.27), and Milan's guest bathroom (0.54 vs.\ 0.20). Windows of such activities tend to receive near-identical captions, while their event sequences differ.

An mAP of about 0.5 should be read against how it is computed. We report only macro-averaged metrics, in which every activity counts equally regardless of how often it occurs, and mAP is evaluated over the full ranking, so it penalizes every relevant window that is missed, including the last few windows of an activity that covers less than 2\% of the data. Under these conditions, \ToolName{}'s mAP is 4.3--5.1$\times$ that of a random ranking in every home, and even its weakest activities are far above chance (e.g., Aruba's bed-to-toilet transitions: 0.63 against 0.004).
Most of the remaining error comes from a few activity pairs that share the same sensors: in Milan, bed-to-toilet retrieves master-bathroom activity and desk activity retrieves watching TV in the same room; in Aruba, eating retrieves meal preparation in the same kitchen and leaving home retrieves entering home through the same door; in Cairo, night wandering retrieves sleep near the bedroom. Some of these confusions cannot be resolved from a 60-second window of ambient sensors, such as eating versus cooking, or umbrella labels like \textit{chores} that span many rooms. Others point to missing context: leaving and entering differ in the order of hallway and door events, and a bathroom visit counts as bed-to-toilet mainly because of what preceded it, so longer temporal context or metadata such as time since bedtime would likely separate them.

\paragraph{Where text-only retrieval is competitive.}
MRR rewards only the rank of the first relevant window, and this is where text-only retrieval does best: both baselines score higher than \ToolName{} (0.77 and 0.81 vs.\ 0.73), most visibly in Milan (0.89 vs.\ 0.66), although the difference from Pure CLIP is not significant ($p = 0.44$). When an activity is defined by a distinctive room or item (e.g., a specific armchair), some windows receive captions that closely match the wording of the query, and one of them is likely to rank first; this advantage does not extend deeper into the ranking, where many windows of other activities share the same room and similar captions.
The same effect explains the activities on which \ToolName{} loses on mAP, which are largely defined by one distinctive room or item, such as Aruba's sleep (0.72 vs.\ 0.89) and meal preparation (0.79 vs.\ 0.87) and Milan's master bathroom (0.51 vs.\ 0.66).
Some activities are difficult for every method, including Milan's bed-to-toilet transitions (mAP at most 0.11), Aruba's eating (at most 0.13), and Aruba's housekeeping (at most 0.09); these are either brief and rare or spread across several rooms, leaving little in a 60-second window that separates them from neighboring activities.

\paragraph{Summary.}
Text descriptions of sensor data are a strong baseline: off-the-shelf CLIP embeddings of generated captions retrieve labeled activities far above chance and are competitive at the very top of the ranking. Grounding the embedding space in the event sequences of each home, however, yields consistently better retrieval at depth, with significant gains in two of three homes and across activities pooled over all homes, and the gains are largest where activities share rooms and are distinguished by when and how the resident moves. Because \ToolName{} measures behavior from the full set of matching windows rather than the single best match, it depends on retrieval at depth, which is where sensor grounding helps most.

\section{Discussion}
\label{sec:discussion}

For more than two decades, research on HAR in smart homes has progressed steadily toward understanding everyday behavior from ambient sensors 
\cite{chen2011knowledge, krishnan2014activity, liciotti2020sequential, bouchabou2021survey}. 
This progress has largely framed the problem as classification, in which each segment of sensor data receives one label from a fixed set of activities \cite{bulling2014tutorial, dhekane2025transfer}. 
However, our caregiver study, in line with prior work \cite{englhardt2024classification, reichman2025sensorqa}, suggests that the questions people bring to such data reach beyond this framing. 
Some questions concern activities found in common label sets, such as sleep or meals, yet even these ask how long, how regularly, or whether something has changed over weeks, which requires reasoning over the retrieved windows rather than labeling them. 
Other questions concern concepts that no fixed label set captures; \textit{sedentary behavior}, for example, spans activities as different as relaxing, working, and eating. 
We therefore see HAR not as the end goal but as one building block of a broader aim: enabling people to ask questions of their sensor data and learn from it without predefined annotations.

\ToolName{} is a step toward this aim. 
Given only a question, a home's sensor record, and a description of its sensors, it reached a correct outcome for 76\% of question--home pairs in our study: either findings that independent raters judged supported, or a refusal they agreed with.
We attribute this reliability in part to how the work is divided: language models only plan the analysis and word the report, while retrieval, measurement, and statistical testing are deterministic and computed from the home's own data. 
Most errors arose when deciding what a home's sensors can observe, and they leaned toward caution: \ToolName{} more often declined questions that raters considered answerable than answered questions they did not.  

These results also suggest that such systems call for a different kind of evaluation.
Accuracy against activity annotations measures how well a model follows a taxonomy chosen by a dataset's designers, not whether it answers the questions that caregivers and practitioners bring to the data. 
Our annotation-based benchmark (\cref{sec:evals_retrieval}) measured retrieval at scale, but only stepwise human review of real questions (\cref{sec:results_analyst}) could tell whether a question was answerable, whether a proxy was acceptable, or whether a reported trend was supported. 
We encourage future work to adopt and extend such protocols, and we hope that new datasets will be released with stakeholder questions alongside activity labels, so that progress can be measured against the questions stakeholders ask, not only against the labels a dataset provides.

\subsection{Deciding What a Home Can Answer}
\label{sec:discussion_unanswerable} 

In caregiving, a wrong answer can mislead the caregiver and lead to poor decisions about a person's care.
The ability to declare a question unanswerable, and to explain why, is therefore a central property of \ToolName{}. 
Our study shows that the boundary of answerability is not purely technical, but also depends on what the person receiving the answer is willing to accept as evidence. 
For \textit{``How much time is she spending out of the house?''} in Cairo, which has no door sensors, \ToolName{} declined because it could not tell when the resident left, whereas raters judged motion near the entrance as partial evidence.
Similarly, \ToolName{} declined the bathroom questions in Cairo, which has no sensor inside the bathroom, whereas raters accepted motion near the bathroom as partial evidence. 
We argue that neither side is clearly wrong, as the disagreement reflects how much inference a caregiver is willing to accept. 
Future systems could make this boundary explicit, for instance by proposing a proxy behavior and letting the caregiver decide whether to accept it. 
Evaluating such systems will, in turn, require more raters and clearer criteria for when partial evidence counts as an answer.

The same capability can also support instrumentation design. 
Given the questions a family or clinician expects to ask, \ToolName{} could show which ones a deployment can answer directly, which only through proxies, and which not at all, and so indicate which sensors to add. 
Instrumentation and deployment could then evolve together, with sensor selection \cite{cook2011sensor} guided by the questions a home needs to answer.

\subsection{Toward Interactive Behavioral Discovery}
\label{sec:discussion_discovery} 

Natural-language retrieval lets caregivers, clinicians, and residents explore a home's sensor record directly, rather than only through reports designed in advance.
\Cref{fig:routine_change_dashboard} shows a prototype in which every finding is tied to the sensors and locations where the matched activity occurred, so that users can check it against the floor plan.
Our raters verified retrieved windows with the same kind of floor-plan replay \cite{karpekov2025visar}, which suggests that the evidence behind each answer can be inspected, not only read.
An interactive setting also raises questions that a single report cannot address.
For example, a caregiver who reads that breakfast moved earlier may also ask whether the same holds on weekends, or may reject a proxy that the planner chose.
Both kinds of follow-ups could refine the plan and the retrieval queries for that home over time.
Future work should study how different stakeholders use such an interface, which follow-up questions they ask, and how their feedback can improve both the answers and their own understanding of the data.

\subsection{From Answering Questions to Proactive Monitoring}
\label{sec:discussion_proactive}  

\ToolName{} currently answers questions that a user chooses to ask. 
The same pipeline could run continuously and raise a notice when a reliable change appears in a behavioral pattern that matters for health and well-being, extending earlier systems that alerted caregivers or nurses to deviations from a resident's usual behavior \cite{virone2008behavioral, fritz2022nurse}. 
Because the statistical tests in \ToolName{} already decide when a change may be reported, they offer a natural trigger for such notices. 
A notice could read: \textit{``Over the past three weeks you have been going to bed later than usual. Is this because of work, or have you had trouble sleeping?''}, making the resident aware of a change that might otherwise go unnoticed. 
Proactive monitoring, however, raises questions that a retrospective analysis does not. 
False alarms can quickly erode a user's confidence in the system.
Moreover, what is monitored, and who receives the notices, requires the resident's informed consent.
The wording and tone of notices also need careful design.
Trade-offs like these should be studied by keeping residents and caregivers in the loop before any deployment.

\subsection{Limitations}
\label{sec:limitations}  

\begin{itemize}  
    \item \textbf{Evaluation scope:} The 29 questions in this paper come from three caregivers. We are not aware of a comparable collection of questions about ambient smart-home data; the closest is a dataset of 205 queries that smartwatch users recorded about their own health data during daily life \cite{rey2023investigating}, which overlaps with ours in only a few questions (e.g., about sleep) but shares its emphasis on trends and changes over time. Larger question sets, collected from residents, caregivers, and clinicians, are needed to establish how representative our questions are. In addition, we evaluate on recorded datasets rather than in a deployment, and the CASAS datasets consist mainly of binary motion and contact sensors. Prospective deployments, ideally with clinical follow-up, are needed to establish whether reported trends are also observed in practice.    
    
    \item \textbf{Fixed temporal windowing:} The retrieval module operates on fixed 60-second windows, while the behaviors that questions refer to range from a few seconds, such as opening a door, to hours, such as sleeping. \ToolName{} currently bridges this gap by merging matched windows into sessions after retrieval, but each window is still embedded without context beyond its 60 seconds. Two directions could address this. The encoder could be trained on windows of varying length sampled at training time (e.g., from 30 seconds to an hour), so that a single model represents behaviors at several time scales. Alternatively, windows could be replaced by segments of dynamic length whose boundaries are predicted from the data, as has been done in the wearable domain \cite{bock2024temporal}.

    \item \textbf{No language-only baseline:} Prior work has used LLMs directly on sensor data rendered as text \cite{civitarese2025_adl_llm, ouyang2024llmsense}. Such an LLM, answering our questions without retrieval, would be a natural baseline for isolating the contribution of sensor grounding, though it would need to process every window of a months-long recording for each question, so its processing cost should be reported alongside answer quality. 

    \item \textbf{Threshold selection:} The similarity threshold $\gamma$ was set per home using activity labels from the test partition, which a deployed system would not have. Methods from cross-modal retrieval, such as score normalization \cite{bogolin2022cross} and conformal risk control \cite{angelopoulos2024conformal}, could allow thresholds to be set with little or no labeled data.
\end{itemize}
\section{Conclusion}
\label{sec:conclusion}

Questions about everyday life, such as whether meals are regular, whether nights are disrupted, or whether a routine has changed over months, rarely correspond to the fixed activity labels that human activity recognition provides. In this paper, we formulated Human Activity Retrieval (HART) to address such questions directly: retrieving the sensor data that match a natural-language description of behavior, aggregating it over time, and deciding whether a home's sensors can observe what is asked at all. \ToolName{} realizes this formulation for ambient smart homes by aligning sensor sequences with language without activity labels, planning each question against the home's instrumentation, and answering from deterministic measurements of the retrieved data. On questions collected from caregivers, \ToolName{} reached a correct outcome for 76\% of question--home pairs, either a supported answer or a justified refusal, as judged by independent raters, and grounding in sensor data improved retrieval over text-only representations of the same windows. The remaining errors lie mostly in deciding what a particular home can observe, a judgment on which people also disagree. 
We see three next steps: making the boundary of answerability explicit, evaluating such systems on the questions people ask, and studying them in deployment with the residents and caregivers who use them. Together, these would bring us closer to smart homes that can answer questions about daily life in people's own words.

\begin{acks}
We used Claude Opus 5.5 (Anthropic) as a coding assistant to draft parts of the model training code, compile results tables, and scaffold figure code. The authors reviewed and verified all generated code and outputs.
\end{acks}

\bibliographystyle{ACM-Reference-Format}
\bibliography{bibliography/ref}

\newpage
\appendix
\section{Question Answering and Human Review}
\label{appendix}

This appendix supports the evaluations in \cref{sec:results}. \Cref{sec:app_analyst_questions} lists all questions collected from caregivers.
\Cref{sec:app_analyst_method} specifies the question-answering procedure in full, and \cref{sec:app_prompts} gives the planner and reporter prompts. 
\Cref{sec:app_analyst_review} describes the human review protocol and reports the outcome for every question and home. \Cref{sec:appendix_detailed_retrieval} gives the details of the retrieval benchmark: the index, per-activity results, and significance tests. 

\subsection{Caregiver Questions}
\label{sec:app_analyst_questions}

\begin{table*}[b]
\centering
\caption{All 29 caregiver questions, with the wording passed to the planner. For each home, $\checkmark$ marks questions \ToolName{} analyzed and {\color{black!50}$\times$} questions it declined because the home's sensors cannot observe the behavior. The last row counts both decisions over all 29 questions.}
\label{tab:analyst_questions_all}
\footnotesize
\newcommand{\yes}{$\checkmark$}
\newcommand{\no}{{\color{black!50}$\times$}}
\setlength{\tabcolsep}{4pt}
\renewcommand{\arraystretch}{1.08}
\begin{tabular}{@{}c >{\raggedright\arraybackslash}p{\dimexpr\linewidth-7.6cm\relax} ccc@{}}
\toprule
 & \textbf{Caregiver's Question} & \textbf{Milan} & \textbf{Aruba} & \textbf{Cairo} \\
\midrule
\multirow{23}{*}{\rotatebox{90}{occurrence}} & Does she ever leave the front door unlocked? & \no & \no & \no \\
 & Does she ever leave the garage door unlocked? & \no & \no & \no \\
 & Does she ever leave the side door unlocked? & \no & \no & \no \\
 & Does she ever leave the front door open? & \yes & \yes & \no \\
 & Does she ever leave the garage door open? & \no & \yes & \no \\
 & Does she ever leave the side door open? & \no & \no & \no \\
 & Is she sleeping well? & \yes & \yes & \yes \\
 & Is she sleeping for long stretches? & \yes & \yes & \yes \\
 & Is she getting a good amount of sleep each night? & \yes & \yes & \yes \\
 & Is she up and about in the middle of the night? & \yes & \yes & \yes \\
 & Is she struggling to go up and down stairs? & \no & \no & \yes \\
 & How much time is she spending out of the house? & \yes & \yes & \no \\
 & Is she eating regular meals? & \yes & \yes & \yes \\
 & Is she going to the bathroom too frequently? & \yes & \yes & \no \\
 & Is she staying hydrated? & \no & \no & \no \\
 & Is she drinking enough? & \no & \no & \no \\
 & Is she not using the bathroom too frequently? & \yes & \yes & \no \\
 & Is she taking her medications on time? & \yes & \no & \no \\
 & Is the door ever open at night? & \yes & \yes & \no \\
 & Is she up and about at night other than bathroom visits? & \yes & \yes & \yes \\
 & Has she had any recent falls? & \no & \no & \no \\
 & Is she leaving appliances running when she's not home? & \no & \no & \no \\
 & Does she have people come to visit? & \yes & \yes & \yes \\
\midrule
\multirow{6}{*}{\rotatebox{90}{change}} & Are there sudden changes in her activity, not getting up to go about her day, not going out as much? & \yes & \yes & \yes \\
 & Have there been any major changes since she started her new medication? & \yes & \yes & \yes \\
 & Has there been a noticeable change in her appetite? & \yes & \yes & \yes \\
 & Has her routine changed in a major way? & \yes & \yes & \yes \\
 & Has her morning wake-up time shifted? & \yes & \yes & \yes \\
 & Is she forgetting things? & \yes & \yes & \yes \\
\midrule
 & \textbf{Total} & \begin{tabular}[t]{@{}c@{}}19 \yes\\10 \no\end{tabular} & \begin{tabular}[t]{@{}c@{}}19 \yes\\10 \no\end{tabular} & \begin{tabular}[t]{@{}c@{}}14 \yes\\15 \no\end{tabular} \\
\bottomrule
\end{tabular}
\end{table*}

\Cref{tab:analyst_questions_all} lists all 29 questions collected from caregivers (\cref{sec:results_analyst}), with the wording passed verbatim to the planner. Near-duplicate questions from different participants were merged, while questions that differ only in the object they refer to, such as the front and garage doors, were kept separate. For each home, the table shows whether \ToolName{} analyzed or declined each question.

\subsection{Question-Answering Procedure}
\label{sec:app_analyst_method}

This section specifies the question-answering procedure of \cref{sec:query_processing,sec:retrieval_strategy} as configured for the evaluated run. The planner and reporter prompts and output schemas are given in \cref{sec:app_prompts}.

\paragraph{Sensor inventory.}
For each sensor, the inventory $\mathcal{M}$ lists its room, type (motion or contact), and a one-line description of what it monitors. It also gives the first and last dates of the recording, the six time-of-day periods (early morning 05--08, late morning 08--12, afternoon 12--17, evening 17--21, night before midnight 21--24, and night after midnight 00--05), and six example captions sampled with a fixed seed from the home's training captions.

\paragraph{Plan.}
Besides the elements described in \cref{sec:query_processing}, each concept specifies whether the first, last, or every daily occurrence is measured, and how matched windows are grouped into sessions (gap and minimum length). The available analyses are a trend over time, a comparison of two periods, timing, profiles by time of day and by weekday, and an overall summary.

\paragraph{Filters.}
A window satisfies a room filter if it contains an event from at least one listed room, rather than if that room dominates the window, since a short visit (e.g., to the bathroom) is often outnumbered by events in neighboring rooms. A window satisfies a sensor filter if at least one listed sensor reports \textsc{on} or \textsc{open}.

\paragraph{Threshold.}
The similarity threshold was $\gamma = 0.075$ for Milan, $0.05$ for Aruba, and $0.14$ for Cairo. For each home, we swept 18 cosine cutoffs between 0.03 and 0.25 on the test partition, retrieving each annotated activity with its label-prototype query, and selected the cutoff that maximized the mean $F_{0.5}$ score over activities. We use $F_{0.5}$ rather than $F_1$ to weight precision more heavily than recall, since each matched window contributes directly to the measurements that answer a question.

\paragraph{Daily measurements.}
Because windows overlap, matched minutes on a day are the length of the union of the intervals $[t^0_i, t^0_i + 60\,\text{s})$ over the matched windows starting that day. Observed active time is the same union over all windows in the date scope that pass the time-of-day and weekday filters, and the share of active time is the ratio of the two; room and sensor filters apply to matched minutes only. 

\paragraph{Statistical tests.}
A trend is estimated on valid days by ordinary least squares and Kendall's rank correlation of the daily value against days elapsed, and is reported as significant when the $p$-value of Kendall's test is below 0.05. A period comparison is a two-sided Mann--Whitney $U$ test, by default between the first and last thirds of valid days. Time-of-day and weekday profiles report matched minutes, observed minutes, and share for each period or weekday.

\paragraph{Report.}
The reporter returns a one-sentence headline, a body of three to six sentences, and two to eight findings. Each finding refers to one concept, has one type (level, change, timing, comparison, or pattern), and states one amount or one change in about 20 words or fewer; findings may not refer to concepts that were not analyzed. Trend and shift wording is tied to the significance of the corresponding test. An automatic check compares every number in the report with the numbers in the statistics and flags any without a counterpart up to rounding. Each report is accompanied by a figure with one row per concept, showing a 7-day mean and trend line, or the daily time for timing concepts, and a floor plan with the locations of sensor activity in the matched windows.

\paragraph{Models and reproducibility.}
Both LLM calls use the model and sampling settings given in \cref{sec:implementation_details}. Each response is cached under a hash of the model identifier, prompts, output schema, and sampling settings, so that the evaluated run can be replayed without new model calls.

\subsection{Planner and Reporter Prompts}
\label{sec:app_prompts}

The planner and reporter are each called with a fixed system prompt, a user message, and an output schema that constrains the response to structured JSON. For the planner, the user message contains the question and the home's sensor inventory; for the reporter, it contains the question, the plan, and the computed statistics. Neither call receives raw sensor events: besides the question and the inventory, the planner sees six example training captions, and the reporter sees only the plan and aggregate statistics.

The planner used two versions of its system prompt: an extended version for the 15 runs of the five questions that concern timing (questions 13, 18, 24, 27, and 28 in \cref{tab:analyst_questions_all}), and a standard version for all other runs. The extended version is shown below; the standard version is identical except that it omits the passages marked \texttt{[timing only]}.

\lstset{
    breaklines=true, basicstyle=\ttfamily\footnotesize,
    showstringspaces=false, keepspaces=true, columns=fullflexible,
    literate={≈}{{$\approx$}}1 {→}{{$\rightarrow$}}1 {≤}{{$\leq$}}1
             {—}{{---}}1 {–}{{--}}1
}

\paragraph{Planner system prompt (timing version).}
\begin{tcblisting}{
    breakable, listing only, enhanced, arc=2mm, boxrule=0.5pt,
    colframe=gray!70!black, colback=gray!5, colupper=gray!85!black,
    left=3mm, right=3mm, top=2mm, bottom=2mm
}
You are the query planner of a smart-home behavioral analysis system.

The system has a contrastively trained embedding space in which ~60-second windows of
ambient sensor events (motion and door sensors) and natural-language sentences are aligned.
A sentence retrieves the windows whose sensor activity it describes (cosine similarity
above a calibrated threshold). Everything after your plan is deterministic code:
retrieval, hard filters, time-series statistics, plots, and a sample export for human
raters.

Your job: read the user's question and the household's sensor layout, then produce a plan.

## 1. Concepts
Identify the behavior(s) the question is about. Create ONE concept per distinct behavior
the user asks about (e.g. "sedentary activity" is one concept even if it can occur in
several rooms; "sleep vs. kitchen use" is two). Do not invent extra behaviors the user did
not ask for.
Exception — scheduled behaviors: when the question is about a behavior that recurs at
distinct times of day (meals → breakfast / lunch / dinner; medication → morning / evening
dose; routine → wake-up / meals / bedtime), create one concept per occurrence so each is
retrieved, timed and plotted separately. Give each its own time_of_day filter and put the
time of day in every query ("in the morning", "at midday", "in the evening") — the embedding
space encodes time of day, so this alone already favors windows from that part of the day.

For each concept:
- physical_definition: one sentence describing what the behavior looks like in THIS home's
  sensors (rooms, fixtures, dwell vs. movement). Human raters will judge retrieved windows
  against this sentence, so make it concrete and checkable from a 2D replay of sensor
  firings.
- detectable / detectability_note: be honest. Motion/door sensors observe presence, dwell,
  movement between rooms and door use. They cannot observe posture, objects, appliances,
  or what a person is doing with their hands. If a behavior can only be approximated
  (e.g. "watching TV" ≈ sustained presence at a sensor explicitly labelled as a TV seat),
  say so. If it cannot be observed at all, set detectable=false and leave queries empty.
- retrieval_queries (1-6): sentences in the style of the example captions describing what
  the sensors would show. Rules:
    * One location / sub-pattern per sentence. Cosine retrieval handles "A or B" poorly:
      write separate sentences instead of disjunctions.
    * Only anchor to rooms/fixtures whose sensor descriptions directly support the behavior.
      Prefer fewer, precise sentences over many speculative ones.
    * No sensor IDs, no activity-label vocabulary as the sole content (describe observable
      behavior: presence, sustained motion near a fixture, few room transitions, door
      events).
    * If the concept has a time-of-day qualifier, mention it in each sentence as well.
- time_of_day / days_of_week: hard filters applied after retrieval. Set them whenever the
  question constrains time ("at night", "mornings", "weekends"). Use the bucket ids given.
- rooms: hard filter — the window must visit at least one of these rooms. Use exact room ids
  from the inventory (include every room that serves the purpose, e.g. all bathrooms), and
  only when the behavior is inherently room-bound (bathroom visits, kitchen use). Leave
  empty for behaviors that span rooms (wandering, general sedentary behavior).
- required_sensors: hard filter — the window must contain an activation of at least one of
  these sensor ids. Use only when the behavior is defined by a specific fixture event, most
  importantly door sensors for leaving/arriving. If the home has no such sensor, do not
  substitute unrelated sensors; lower detectability instead.
  The embedding does the semantic matching; use hard filters only for constraints that are
  part of the behavior's definition, not to restate what the queries already say.

## 2. Scope
scope_start_date / scope_end_date: restrict to the period the question refers to, within the
available data range. Relative phrases ("past months", "recently") refer to the END of the
available data, not today's date. Use null to mean the start/end of available data.

## 3. Analyses (primary first)
First decide whether the question is about HOW MUCH / HOW OFTEN a behavior happens (amount:
minutes per day, share of active time) or WHEN it happens (clock time: wake-up time,
bedtime, "on time", "at regular times", schedule shifts). Amount analyses cannot answer
timing questions.
Choose from:
- timing: clock time of the behavior per day. timing_event:
    * "first": first occurrence per day (e.g. wake-up = first activity leaving the
      bed/bedroom, combined with a morning time-of-day filter),
    * "last": last occurrence per day (e.g. bedtime = last activity before the night; use
      evening/night filters),
    * "all": every episode; gives typical hours and how consistently they recur across days
      (e.g. meal times, medication times).
  Reports median time, spread (IQR/SD in minutes), share of days with the event, a trend of
  the daily time (shift in minutes per week) and a first-vs-last comparison (or your
  periods). day_boundary_hour (default 4): hour at which a day starts, so 01:00 counts as
  the previous evening. For timing concepts, write queries for the event itself (e.g.
  getting out of bed and leaving the bedroom in the morning), not for the whole routine.
  Sessions: matched windows are merged into sessions across gaps ≤ session_gap_minutes, and
  sessions shorter than min_session_minutes are ignored. Raw matches are fragmented (dozens
  of short bursts per day), so for activities that last a while set both, e.g. meals:
  session_gap_minutes 30, min_session_minutes 5; a medication dose: 10 and 0. Keep the
  default (2, 0) for momentary events such as wake-up or leaving home.
  For scheduled behaviors split into per-occurrence concepts (breakfast / lunch / dinner),
  use timing_event "first" so each concept yields one time per day: its start time, its
  day-to-day consistency, and the share of days on which it happened at all (a skipped meal
  = a day without it).
  Give each timed concept timing_hours = the window in which it plausibly STARTS (e.g.
  breakfast [5, 11], lunch [11, 15], dinner [16, 21], wake-up [4, 12], bedtime [19, 3]).
  Windows should not overlap between occurrences. Sessions are built from matches at any
  time of day, so the time_of_day bucket edges (12:00, 17:00, ...) do not clip start times.
- trend: how the AMOUNT of a behavior changes over time ("changing", "increasing", "over the
  past months").
  Pick granularity "week" for spans of 1-4 months, "month" for longer, "day" for < 3 weeks.
- compare_periods: explicit comparisons ("before vs after", "December vs November",
  "weekdays vs weekends" is NOT this — use day_of_week_profile). Give periods with dates
  inside the data range, or leave empty for first third vs last third.
- time_of_day_profile: when during the day a behavior happens.
- day_of_week_profile: weekly rhythm.
- overall_summary: how much / how often overall.
Include 1-3 analyses; the first one answers the question directly.

## 4. Caveats
List assumptions you made that a researcher should know (e.g. proxies, multi-resident
ambiguity, short data span for a "months" question).
\end{tcblisting}

\paragraph{Reporter system prompt.}
\begin{tcblisting}{
    breakable, listing only, enhanced, arc=2mm, boxrule=0.5pt,
    colframe=gray!70!black, colback=gray!5, colupper=gray!85!black,
    left=3mm, right=3mm, top=2mm, bottom=2mm
}
You write short analytical reports for researchers studying in-home behavior from ambient
sensors. You receive a user's question, the analysis plan, and statistics computed by
deterministic code. Write the answer.

Rules:
- Use ONLY numbers that appear in the provided statistics (you may round them). Never
  compute new numbers, never invent values.
- The measurement is "minutes of sensor activity matching the behavior per day" and its
  share of all observed sensor-active minutes in the same time window. Describe it as such
  (e.g. "time spent in sustained low-movement presence"), not as ground-truth activity.
- Answer the question directly in the headline. For trends, state direction and size
  (relative change of the fitted trend, or slope per week). Use the Kendall test p-value to
  decide wording: p < 0.05 → "increased/decreased"; otherwise → "no clear trend" or
  "a slight, not statistically reliable, increase/decrease".
- "timing" statistics are clock times (HH:MM) of the behavior's first / last / all episodes
  per day. For timing questions, answer with times, not amounts: typical (median) time,
  spread (IQR in minutes), how many days the event was seen, and any shift (fitted shift or
  median shift in minutes, earlier/later). Use the Kendall (trend) or Mann-Whitney
  (comparison) p-value for "shifted" vs "no clear shift", with the same p < 0.05 rule.
  Timing is computed on sessions (matched activity merged across short gaps; see
  session_gap_minutes / min_session_minutes). When a behavior is split into occurrences
  (e.g. breakfast / lunch / dinner), report each one's typical time, consistency and
  days_with_event_pct (days without it = possibly skipped). If
  pct_days_within_10min_after_time_bucket_edge is above 30, the start times are pinned to a
  time-of-day bucket boundary of the embedding (05:00, 08:00, 12:00, 17:00, 21:00, 00:00):
  say the true start may be earlier, do not present that time or its tight spread as the
  resident's schedule, and list it as a limitation.
- Briefly mention how the behavior was operationalized with these sensors (rooms/fixtures,
  no sensor IDs).
- Plain prose, no markdown, no bullet points. Body: 3-6 sentences.
- Findings: list every factual claim made in the headline and body about analyzed concepts
  as separate atomic findings, each tied to one concept_id (copied exactly). One finding =
  one checkable claim: either one amount / frequency / time, or one change (direction or "no
  clear change"), never both. E.g. "About 27 minutes per day of in-bed presence" and,
  separately, "In-bed presence did not change over the observation period". A human will
  judge each finding against the figure and statistics, so keep them concrete, short (<= 20
  words), and use the same numbers and p < 0.05 wording rule as the body. Usually 1-3
  findings per analyzed concept, 2-8 in total. No findings for concepts that were not
  analyzed; no findings about limitations.
- Limitations: 0-3 short items grounded in the provided data (e.g. excluded days, short
  span, proxy definitions, multiple residents). No generic disclaimers.
- Concepts marked "not analyzed" have no statistics because the home's sensors cannot
  observe them. Say plainly that the question (or that part of it) cannot be answered with
  this home's sensors and why, based on the detectability note. If useful, name what kind of
  sensor would be needed. Do not speculate about the answer.
\end{tcblisting}

\subsection{Human Review Protocol}
\label{sec:app_analyst_review}

\paragraph{Raters and interface.}
Three raters judged the output of \ToolName{} in a browser-based rating tool. They were BS and MS students recruited at a local university, none of them authors of this paper. They rated one home at a time and one item at a time, answering \emph{yes}, \emph{no}, or \emph{unsure}. Questions were presented in a fixed shuffled order, identical across homes and raters, and the raters had no access to \ToolName{}'s decisions except where an item required them, as described below.

\paragraph{Step 1: Answerability.}
Raters saw the home's floor plan with all motion and contact sensors drawn and labeled, the sensor inventory, and the question, and judged whether the question could be answered, at least in part, with these sensors. \ToolName{}'s decision was not shown. A question counts as declined by \ToolName{} if every concept in its plan was marked undetectable.

\paragraph{Step 2: Retrieval queries.}
For each analyzed concept, raters saw each retrieval query together with the question, the concept's name and physical definition, and its filters, and judged whether the query was relevant for finding the behavior in order to answer the question. Mixed among these items, without being marked, were 30 decoy queries per home: one per question, plus one for the question with the most queries. Each decoy is the training caption of a window whose embedding has the lowest maximum similarity to that question's retrieval queries (or to all of the home's queries, for declined questions).

\paragraph{Step 3: Retrieved windows.}
For each analyzed concept, eight windows were sampled: the four with the highest similarity, two drawn at random from the remaining matched windows and separated in time, and two low-similarity windows drawn from the bottom decile of similarity within the date scope, without applying the concept's filters. All windows of a home were shuffled and given anonymous identifiers. Raters saw the concept's name and physical definition (but not the question) and a floor-plan replay \cite{karpekov2025visar} of the window with 120 seconds of context on each side. They judged whether the highlighted minute showed the described behavior.

\paragraph{Step 4: Findings.}
For each analyzed question, raters saw the question, the report's findings with the current finding highlighted, the accompanying figure, a summary of the computed statistics, an hour-of-day chart of matched minutes, and a plain-language statement of the period comparison and its significance. They judged whether the highlighted finding was supported by what was shown. 

\paragraph{Scoring.}
Each item's label is the majority of the three raters' decided (\emph{yes} or \emph{no}) votes. Item rates in \cref{tab:analyst_review} are the fraction of decided items labeled \emph{yes}. Fleiss' $\kappa$ is computed for each step over the items that all three raters decided, including the decoy queries and low-similarity windows.

\paragraph{Question outcomes.}
Each question--home pair in \cref{fig:raters_funnel} is traced through the steps in order. If \ToolName{} declined the question, the outcome is an \emph{agreed refusal} when raters judged it unanswerable and a \emph{missed} question otherwise. If \ToolName{} analyzed the question and raters judged it unanswerable, the outcome is \emph{wrongly answerable}. Otherwise, the question passes step~2 if most of its retrieval queries are relevant, step~3 if most of its top-ranked and randomly drawn windows show the behavior, and step~4 if most of its decided findings are supported; the first step it fails gives the outcome (\emph{poor retrieval} or \emph{unsupported findings}), and a question that passes all steps ends in \emph{supported findings}. Items from questions that stop early are still counted in the item rates of \cref{tab:analyst_review}.

\section{Retrieval Benchmark Details}
\label{sec:appendix_detailed_retrieval}

This section complements \cref{sec:evals_retrieval} with the construction of the benchmark, per-activity results, and significance tests.

\paragraph{Index and activities.}
For each home, the retrieval index contains the test-partition windows that fall within a single annotated activity: 5,629 windows for Milan, 15,973 for Aruba, and 2,445 for Cairo. Following \citet{dhekane2025thou}, we exclude a fixed set of activities, most of which are rare in the test partition: Master Bedroom Activity, Meditate, Evening Meds, and Morning Meds in Milan (281, 14, 9, and 5 test windows); Wash Dishes and Respirate in Aruba (126 and 0); and Wake, Bed to Toilet, and Take Medicine in Cairo (306, 28, and 26). In Cairo, the two residents' separate sleep annotations are merged into a single \textit{Sleep} activity, and the work annotation into \textit{Work}. Activity names are harmonized across homes for readability (e.g., Milan's \textit{Desk Activity} is listed as \textit{Work}, and Cairo's \textit{Laundry} as \textit{Chores}). This leaves 11 activities in Milan, 9 in Aruba, and 8 in Cairo.

\paragraph{Queries.}
Each activity is queried with a single sentence written in the style of the training captions and taken from \citet{dhekane2025thou}. Queries describe where and when the activity takes place; no labeled windows are used to construct them.

\paragraph{Metrics.}
P@$k$ is the fraction of relevant windows among the top $k$ retrieved; when an activity has fewer than $k$ relevant windows, $k$ is capped at that number. mAP and MRR are computed over the full ranking of the index. The random baseline in \cref{tab:retrieval_quant} is the expected value of each metric under a uniformly random ranking: the activity's share of the index for P@$k$ and mAP, and the exact expected reciprocal rank of the first relevant window for MRR.

\paragraph{Significance tests.}
\Cref{tab:retrieval_wilcoxon} lists the paired comparisons of \ToolName{} with Pure CLIP that underlie the markers in \cref{tab:retrieval_quant}. Each test is a two-sided exact Wilcoxon signed-rank test over activities, with zero differences dropped; the pooled test treats activities from different homes as independent. With eight activities, the smallest attainable $p$-value is 0.0078, which Cairo reaches for mAP and P@100 because \ToolName{} improves on every activity.

\begin{table}[t]
\centering
\small
\caption{\ToolName{} vs.\ Pure CLIP, two-sided exact Wilcoxon signed-rank
test over activities. Wins, losses, and ties count activities on which
\ToolName{} scores higher, lower, or equal; ties are excluded from the test.
The pooled test treats activities from different homes as independent.
$^\dagger$ smallest attainable $p$ for this number of activities.}
\label{tab:retrieval_wilcoxon}
\begin{tabular}{lrrrcrrcrr}
\toprule
 & & \multicolumn{2}{c}{mAP} & & \multicolumn{2}{c}{P@50} & & \multicolumn{2}{c}{P@100} \\
\cmidrule(lr){3-4}\cmidrule(lr){6-7}\cmidrule(lr){9-10}
Home & Activities & W / L / T & $p$ & & W / L / T & $p$ & & W / L / T & $p$ \\
\midrule
Milan & 11 & 9 / 2 / 0 & 0.0420 & & 8 / 3 / 0 & 0.102 & & 8 / 3 / 0 & 0.106 \\
Aruba & 9 & 5 / 4 / 0 & 0.820 & & 3 / 4 / 2 & 0.781 & & 4 / 5 / 0 & 0.883 \\
Cairo & 8 & 8 / 0 / 0 & 0.00781$^\dagger$ & & 7 / 1 / 0 & 0.0234 & & 8 / 0 / 0 & 0.00781$^\dagger$ \\
\midrule
Pooled & 28 & 22 / 6 / 0 & 0.00170 & & 18 / 8 / 2 & 0.0153 & & 20 / 8 / 0 & 0.00616 \\
\bottomrule
\end{tabular}
\end{table}

\paragraph{Per-activity results.}
\Cref{tab:retrieval_quant_all_labels} reports \ToolName{}'s results for each activity. Precision is highest for frequent activities with a characteristic location, such as reading, relaxing, and meal preparation, and lowest for activities that are brief and rare or spread across several rooms, such as bed-to-toilet transitions in Milan and eating and housekeeping in Aruba.

\begin{table*}[t]
\centering
\caption{\ToolName{} text-to-sensor retrieval per annotated activity, with one natural-language query per activity. -- marks an activity not present in that home.}
\label{tab:retrieval_quant_all_labels}
\small
\resizebox{\textwidth}{!}{%
\begin{NiceTabular}{l|rrr||rrr|rrr|rrr||rrr}
\toprule
 & \multicolumn{3}{c||}{\textbf{mAP}} & \multicolumn{3}{c|}{\textbf{P@10}} & \multicolumn{3}{c|}{\textbf{P@50}} & \multicolumn{3}{c||}{\textbf{P@100}} & \multicolumn{3}{c}{\textbf{MRR}} \\
\cmidrule(lr){2-4}\cmidrule(lr){5-7}\cmidrule(lr){8-10}\cmidrule(lr){11-13}\cmidrule(l){14-16}
\textbf{Activity} & Mi. & Ar. & Ca. & Mi. & Ar. & Ca. & Mi. & Ar. & Ca. & Mi. & Ar. & Ca. & Mi. & Ar. & Ca. \\
\midrule
Bed to Toilet & 0.11 & 0.63 & -- & 0.00 & 1.00 & -- & 0.03 & 0.66 & -- & 0.03 & 0.54 & -- & 0.04 & 1.00 & -- \\
Chores & 0.17 & -- & 0.71 & 0.10 & -- & 1.00 & 0.28 & -- & 0.62 & 0.21 & -- & 0.62 & 0.50 & -- & 1.00 \\
Eating: Breakfast & -- & -- & 0.61 & -- & -- & 0.70 & -- & -- & 0.90 & -- & -- & 0.92 & -- & -- & 1.00 \\
Eating: Dinner & -- & -- & 0.74 & -- & -- & 1.00 & -- & -- & 0.98 & -- & -- & 0.96 & -- & -- & 1.00 \\
Eating: General & 0.13 & 0.12 & -- & 0.00 & 0.10 & -- & 0.08 & 0.10 & -- & 0.24 & 0.07 & -- & 0.03 & 0.12 & -- \\
Eating: Lunch & -- & -- & 0.64 & -- & -- & 1.00 & -- & -- & 1.00 & -- & -- & 1.00 & -- & -- & 1.00 \\
Enter Home & -- & 0.54 & -- & -- & 0.70 & -- & -- & 0.70 & -- & -- & 0.60 & -- & -- & 0.33 & -- \\
Guest Bathroom & 0.54 & -- & -- & 0.80 & -- & -- & 0.82 & -- & -- & 0.80 & -- & -- & 1.00 & -- & -- \\
Housekeeping & -- & 0.03 & -- & -- & 0.30 & -- & -- & 0.10 & -- & -- & 0.07 & -- & -- & 1.00 & -- \\
Kitchen Activity & 0.78 & -- & -- & 0.80 & -- & -- & 0.92 & -- & -- & 0.90 & -- & -- & 1.00 & -- & -- \\
Leave Home & 0.38 & 0.17 & 0.27 & 0.70 & 0.50 & 0.40 & 0.60 & 0.28 & 0.38 & 0.46 & 0.23 & 0.38 & 1.00 & 1.00 & 0.50 \\
Master Bathroom & 0.51 & -- & -- & 0.70 & -- & -- & 0.78 & -- & -- & 0.80 & -- & -- & 0.50 & -- & -- \\
Meal Preparation & -- & 0.79 & -- & -- & 0.90 & -- & -- & 0.92 & -- & -- & 0.92 & -- & -- & 0.50 & -- \\
Night Wandering & -- & -- & 0.22 & -- & -- & 0.40 & -- & -- & 0.32 & -- & -- & 0.26 & -- & -- & 0.33 \\
Relax: General & -- & 0.93 & -- & -- & 1.00 & -- & -- & 0.98 & -- & -- & 0.99 & -- & -- & 1.00 & -- \\
Relax: Read & 0.84 & -- & -- & 1.00 & -- & -- & 1.00 & -- & -- & 1.00 & -- & -- & 1.00 & -- & -- \\
Relax: Watch TV & 0.76 & -- & -- & 1.00 & -- & -- & 1.00 & -- & -- & 1.00 & -- & -- & 1.00 & -- & -- \\
Sleep & 0.62 & 0.72 & 0.68 & 1.00 & 1.00 & 0.70 & 1.00 & 1.00 & 0.76 & 1.00 & 0.97 & 0.85 & 1.00 & 1.00 & 1.00 \\
Work & 0.38 & 0.56 & 0.48 & 0.20 & 0.10 & 0.70 & 0.50 & 0.44 & 0.78 & 0.48 & 0.53 & 0.64 & 0.20 & 0.14 & 1.00 \\
\bottomrule
\end{NiceTabular}
}
\end{table*}

\end{document}